\documentclass[11pt,a4paper]{article}
\usepackage[a4paper,margin=25mm]{geometry}
\usepackage{amsmath,amssymb}
\usepackage{url}
\usepackage{graphicx}
\usepackage{bm}
\usepackage[numbers,sort&compress]{natbib}
\usepackage{caption}
\usepackage{subcaption}
\usepackage[hidelinks]{hyperref}
\newcommand{\agt}{\gtrsim}
\newcommand{\alt}{\lesssim}
\title{Field-driven structure formation in colloidal polymers of magnetic nanoparticles}
\author{Deniz Mostarac$^{1,*}$, Sofia S. Kantorovich$^{2}$ and Philip J. Camp$^{1}$\\[1ex]
\small $^{1}$School of Chemistry, University of Edinburgh, David Brewster Road, Edinburgh EH9 3FJ, Scotland\\
\small $^{2}$Computational and Soft Matter Physics, University of Vienna, Vienna, Austria\\[1ex]
\small $^{*}$Corresponding author: deniz.mostarac@ed.ac.uk}
\date{}

\begin{document}
\maketitle

\begin{abstract}
Colloidal polymers of magnetic nanoparticles (MNPs) with finite magnetic anisotropy are studied using large-scale Brownian-dynamics simulations and the egg model. Such systems exhibit enhanced magnetic response relative to conventional magnetic fluids. The MNPs interact via magnetic dipole-dipole and attractive central potentials, the latter mimicking solvent-mediated interactions in the suspension. The dipole-dipole interaction strength is sufficiently low that aggregation is not spontaneous; applied magnetic fields are used to drive and control self-assembly. The colloidal polymers exhibit irreversible, field-induced aggregation to form either globular or prolate clusters, depending on the balance between the magnetic and solvent-mediated interactions. The static structure factor reveals layering in the elongated clusters perpendicular to the field. Voronoi tessellation shows field-induced swelling and that the local environments of the MNPs can be resolved into distinct	geometries forming core, shell, intermediate, and surface layers. To determine which structural properties are sensitive to magnetic anisotropy, the results are compared with zero- and infinite-anisotropy limiting cases. The field-induced cluster morphology and particle-level internal structure are largely independent of anisotropy, whereas the persistence length and orientation of the polymers within the clusters are not. These results identify the structural scale where finite anisotropy must be retained.
\end{abstract}

\section{Introduction} \label{sec:intro}

A central theme of magnetic soft matter research is that it is possible to leverage the magnetic response of magnetic nanoparticles (MNPs) to engineer and apply tunable soft materials. The macroscopic response of a material can be controlled in a precise manner by chemically coupling the collective magnetic field-induced response of the constituent MNPs to the suspending material, such as a soft polymer matrix or a viscous carrier liquid. The extraordinary potential for applications comes from a combination of factors: single-domain MNPs themselves have well defined and finely controllable magnetic properties \cite{langevin1905a, langevin1905b}; magnetic fields and field gradients can be applied with high spatial resolution; the field intensity can be controlled dynamically; and the suspending materials can be used to produce a wide variety of optical, mechanical, and rheological responses.

Polymer-like mesostructures formed from crosslinked MNPs, broadly called magnetic colloidal polymers (MCPs) \cite{Dreyfus_2005, 2008-benkoski}, arose from the pioneering works on magnetic fluids \cite{elmore38a, resler64a} and provide an opportunity to combine the specificity of chemical (co)polymers with the functionality of MNPs to form new stimuli-controllable materials. References to MCPs can also be found in the literature under the terms `magnetic filaments' or `supracolloidal magnetic polymers'~\cite{sanchez2011semiflexible, mostarac2020impact}. Polymer-like structures are one of the primary morphologies that self-assemble in magnetic fluids, even in the absence of a field \cite{de1970pair, weis1993chain, buzmakov1996structure, 2000-camp-prl, 2006-klokkenburg}. Self-assembly is the main mechanism by which the properties of magnetic fluids, and magnetic soft matter in general, can be manipulated \cite{odenbach2002magnetoviscous, scholten2003origin, taketomi1983magnetic, hasmonay2000magnetic, 2013-kantorovich-prl, klokkenburg2008magnetization, erne2003rotational, bacri1995transient}. However, self-assembly is sensitive to temperature \cite{morales2009particle}, MNP size polydispersity \cite{munoz2015role, ivanov2004chain}, and/or particle shape \cite{2013-kantorovich-sm, tierno2014recent, donaldson2017nanoparticle}. As such, it is challenging to reliably control magnetic-fluid properties through self-assembly. Exploiting the higher-level self-assembly of MNPs crosslinked into mesostructures such as MCPs has been shown to be a feasible route to achieve the control of material properties, including the magnetic response, as compared to classical magnetic fluids \cite{2018-novak, novak2019, zverev2021}.

The surface chemistry of the colloidal particles can also be leveraged to engineer self-assembly in magnetic soft matter. The compatibility of the particle coatings with the suspending material dictates the net nonmagnetic forces between particles, primarily through van der Waals attractions as per the Lifshitz mixing rule~\cite{10.1021/la201387d}. From a theoretical perspective, one of the simplest `atomic' models possessing both central attractions and the anisotropic dipole-dipole interactions is the Stockmayer fluid, and this has been studied extensively \cite{1989-smit, 1993-vanleeuwen, 1992-panagiotopoulos, 1995-stevens, 1981-adams}, especially in terms of fluid-fluid phase separation. Moreover, the nonmagnetic interactions between particles can be `switched' through changes in temperature, solvent (through dialysis), chemical reagents, ionic strength, pH, and photochemical conditions. However, in applications, these stimuli may not be compatible with other components of the system of interest, leading to deleterious side effects or interference. In the context of MCPs, a particular advantage of using magnetic fields of moderate strength is that, to a good approximation, they act solely on the magnetic components of the system. Hence, magnetic fields do not interfere with biological tissues and processes \cite{tietze2015magnetic}.

MCPs were first synthesized as micron-sized latex beads containing magnetic (paramagnetic) material and these formed chains \cite{1998-furst, 1999-furst}. Nowadays, there is a wide range of techniques to synthesize MCP-like systems \cite{2003-goubault, 2005-singh-lm, 2005-singh-nl, Zhou_2008, 2011-wang, 2012-sarkar, 2014-byrom, hill2014colloidal, 2015-bannwarth}. Many of these techniques, however, apply to micron-sized magnetic particles or large nanoparticles (\textit{i.e.}, magnetic-core diameter $> 50~\mathrm{nm}$) that may contain multiple magnetic domains, and offer limited possibilities to engineer the microstructure of the resulting polymer-like structures. The resulting chains also tend to be rather rigid by virtue of the strong dipole-dipole interactions. Rigidity is not necessarily detrimental to the magnetic response of an MCP suspension \cite{kuznetsov2019equilibrium}, but it does put a practical limit on the magnitude of the macroscopic response when a field is applied. Ideally, one would want an MCP that behaves as an ideal polymer without a magnetic field applied. Recent advances in DNA origami technology and programmable DNA-MNP assembly techniques have shown potential to produce flexible, nanoscale MCPs \cite{Tian_2015, liu2016self, xiong2021divalent, lin2020engineering} with highly controllable microstructure, pronounced magnetic response, and desirable polymeric properties \cite{mostarac2022nanopolymers, mostarac2022rheology}. Moreover, recent advances in atomic stencilling promise to open up even more opportunities for MCP synthesis \cite{kim2025patchy}.

Experimental, theoretical, and computational studies have explored the conformations, dynamics, and magnetic and mechanical properties of MCPs under a range of conditions, including applied magnetic fields, fluid flow, and variations in crosslinking architecture and colloid--solvent interactions \cite{2003-cebers, cebers2007magnetic, _rglis_2008, mostarac2020characterisation, 2016-cerda-pccp, kuei2017strings, dempster2017contractile, lusebrink2016behavior, mostarac2022rheology}. MCPs have a broad range of potential applications \cite{cebers2016flexible}. Studies have demonstrated or modelled artificial swimming \cite{2006-gauger, roper2006dynamics}, micromixing \cite{biswal2004micromixing}, reversible cargo capture and transport \cite{yang2017magnetic}, biomimetic cilia \cite{evans2007magnetically}, immunomagnetic separation \cite{cai2018fluidic}, MRI, fluorescent imaging, and combined photothermal/chemotherapy \cite{wang2014multifunctional}, magnetic hyperthermia~\cite{serantes2014multiplying}, and magnetorheological yield response \cite{lopez2009magnetorheology}. Nevertheless, MCPs have not seen much, if any, actual use in industry or medicine, despite the existence of commercially mature MNP-based technologies. This is a missed opportunity: most prospective applications would benefit from magnetic components that generate a pronounced macroscopic response to moderate magnetic fields, at low concentrations, and with well understood and controllable self-assembly and structure formation. Realizing these properties requires MCPs based on single-domain MNPs with finite magnetic anisotropy and an associated energy on the order of the thermal energy~\cite{ruta2015unified, shasha2021nonequilibrium}. 

Magnetic anisotropy is the directional dependence of a particle's magnetic properties on its body-fixed crystallographic directions. It arises from particle shape, crystal structure, and surface effects, and determines the freedom of the magnetic moment within the particle. A preferred crystallographic direction for alignment of the magnetic moment is called an easy axis, and there can be multiple easy axes for a given MNP. In practice, however, one commonly uses an effective uniaxial representation, in which the anisotropy is described by a barrier-equivalent parameter incorporating the combined influence of the above-mentioned contributions~\cite{mamiya2020estimation, ACTIS2022169962}.  Here and throughout this work, we refer to this effective uniaxial anisotropy representation, with $K\geq0$. This effective constant should not be confused with the bulk cubic magnetocrystalline constant of magnetite, which is negative at room temperature. The associated energy barrier to rotation of the magnetic moment relative to the particle body is $KV_\mathrm{m}$, where $K$ is the magnetic anisotropy coefficient and $V_\mathrm{m}$ is the magnetic-core volume. For a specified material and temperature, the dimensionless anisotropy parameter is
\begin{equation}
\sigma = \frac{KV_\mathrm{m}}{k_\mathrm{B}T},
\label{eq:sigma}
\end{equation}
where $k_\mathrm{B}$ is Boltzmann's constant and $T$ is the temperature. $\sigma$ is directly proportional to the magnetic-core volume and can therefore serve as a measure of particle size. Particle size also relates to the magnetic moment magnitude, $\mu = M_\mathrm{sat}V_\mathrm{m}$, where $M_\mathrm{sat}$ is the saturation magnetization of the magnetic material. The dipolar coupling constant characterizes the strength of dipole-dipole interactions in comparison to the thermal energy and is given by
\begin{equation}
    \lambda = \frac{\mu_{0}\mu^{2}}{4\pi d^{3}k_\mathrm{B}T},
    \label{eqn:lambda}
\end{equation}
where $\mu_{0}$ is the magnetic permeability of vacuum, and $d$ is the steric or hydrodynamic diameter of the particles. For particles made from the same material, increasing particle size generally increases both $\sigma$ and $\lambda$: larger particles have stronger dipolar interactions and a greater tendency to aggregate, while smaller particles have weaker dipolar interactions and are also more superparamagnetic. This correlation is not universal across different materials, because $K$ and $M_\mathrm{sat}$ can vary independently; $\sigma$ and $\lambda$ can therefore be varied independently by using different materials or coatings. Previous theoretical and computational studies of MCPs have largely treated two idealized limits: $\sigma = 0$ (superparamagnetic) in which the magnetic moment can respond freely without a body-fixed anisotropy barrier; and $\sigma = \infty$ (ferromagnetic) in which the magnetic moment is locked to the particle easy axis. Neither limit captures the finite energy barrier that allows the magnetic moment to relax thermally relative to the particle body while remaining coupled to its easy axis. The missing link is therefore not anisotropy in isolation, but how this size-dependent coupling between magnetic moments, dipolar interactions, and anisotropy affects aggregate structure, magnetic response, and MCP chain conformations.

This work addresses two questions. In a regime without spontaneous aggregation driven by dipole-dipole interactions, how do applied magnetic fields and solvent quality control the morphology and internal structure of MCP aggregates? And at which structural scale (individual MNPs, MCPs, or clusters) does finite magnetic anisotropy leave a measurable signature? To this end, this work presents a large-scale simulation study of the self-assembly of MCP homopolymers containing MNPs with realistic, finite anisotropy ($\sigma=5$). The methodology enables long time-scale simulations and the evaluation of bulk structural properties while explicitly resolving internal dipole relaxation mechanisms, known as intrawell and interwell (N\'eel) relaxation in the terminology of Ref.~\cite{raikher2004nonlinear}, together with MNP and MCP rotational motion on the corresponding Brownian timescales. MNP solvophobicity/solvophilicity and applied magnetic fields are used as control parameters to navigate self-assembled morphologies. The internal structure of the self-assembled clusters, and the properties of the MCPs within them, are compared for MCP suspensions with zero, finite, and infinite anisotropies, thereby connecting with earlier computational studies focused on the two limiting cases, but providing a broader view on how MNP properties affect bulk structure and self-assembly.

The rest of the article is organized as follows. The simulation model, methods, parameters, and analysis are summarized in Section~\ref{sec:methods}. The Results and Discussion section is split into several parts including visualization (\ref{sec:res_visual}), self-assembly kinetics (\ref{sec:res_kinetics}), scattering functions (\ref{sec:res_scattering}), and intracluster structure (\ref{sec:res_voronoi}), followed by a brief comparison of selected results for systems with $\sigma = 0$, $5$, and $\infty$ (\ref{sec:res_anisotropy}). Section~\ref{sec:conclusions} concludes the article.

\section{Simulation model and methods} \label{sec:methods}

\subsection{Simulation methods} \label{sec:methods_methods}

Brownian dynamics (BD) simulations were performed according to the Ermak and McCammon propagation scheme \cite{ermak1978brownian, schlick2010molecular} using a combination of \emph{Pressomancy} \cite{stekajack_pressomancy} and \emph{ESPResSo}  \cite{weik2019espresso, grad_2026_20450775} software packages. The overdamped equations of motion for particle $i$ are
\begin{eqnarray}
    \bm{v}_{i}      &=& \frac{1}{\Gamma^\mathrm{trans}}\bm{f}_{i}    + \sqrt{\frac{2k_\mathrm{B}T}{\Gamma^\mathrm{trans}}}\bm{\xi}_{i}^\mathrm{trans}, \label{eq:BD_trans} \\
    \bm{\omega}_{i} &=& \frac{1}{\Gamma^\mathrm{rot}}  \bm{\tau}_{i} + \sqrt{\frac{2k_\mathrm{B}T}{\Gamma^\mathrm{rot}}}  \bm{\xi}_{i}^\mathrm{rot}, \label{eq:BD_rot}
\end{eqnarray}
where $\bm{v}_{i}$ and $\bm{\omega}_{i}$ are the translational and rotational velocities of the particle, $\bm{f}_{i}$ and $\bm{\tau}_{i}$ are the net force and torque acting on the particle, $\Gamma^\mathrm{trans}$ and $\Gamma^\mathrm{rot}$ are isotropic, scalar friction coefficients, and $\bm{\xi}_{i}^\mathrm{trans}$ and $\bm{\xi}_{i}^\mathrm{rot}$ represent the stochastic force and torque acting on a particle arising from the implicit carrier liquid. Here, $\bm{\omega}_{i}$ is the angular velocity of the particle body, which carries the body-fixed unit vector $\bm{n}_{i}$ (the easy axis, Section~\ref{sec:methods_model}). The stochastic, white-noise forces and torques satisfy the relationships \cite{uhlenbeck1930theory}
\begin{subequations}
\begin{eqnarray}
    \left\langle{\xi}_{i}^\alpha(t)\right\rangle &=& 0, \\
    \left\langle{\xi}_{i}^\alpha(t){\xi}_{j}^\beta(t')\right\rangle &=& \delta_{ij}\delta_{\alpha\beta}\delta(t-t'),
\end{eqnarray}
\label{eq:stoh_cond}
\end{subequations}
where $\alpha,\beta = x,y,z$, and $\xi_{i}^\alpha$ is the $\alpha$ component of the vector $\bm{\xi}_{i}$. The angular brackets denote an average over realizations of the stochastic noise. Note that, here, hydrodynamic interactions are neglected. They do not affect the static properties discussed in this work, but would modify the absolute rates of the aggregation kinetics in Section~\ref{sec:res_kinetics}, which we only compare in relative terms.

\subsection{Simulation model} \label{sec:methods_model}

\begin{figure}[t]
    \centering
    \includegraphics[width=0.85\linewidth]{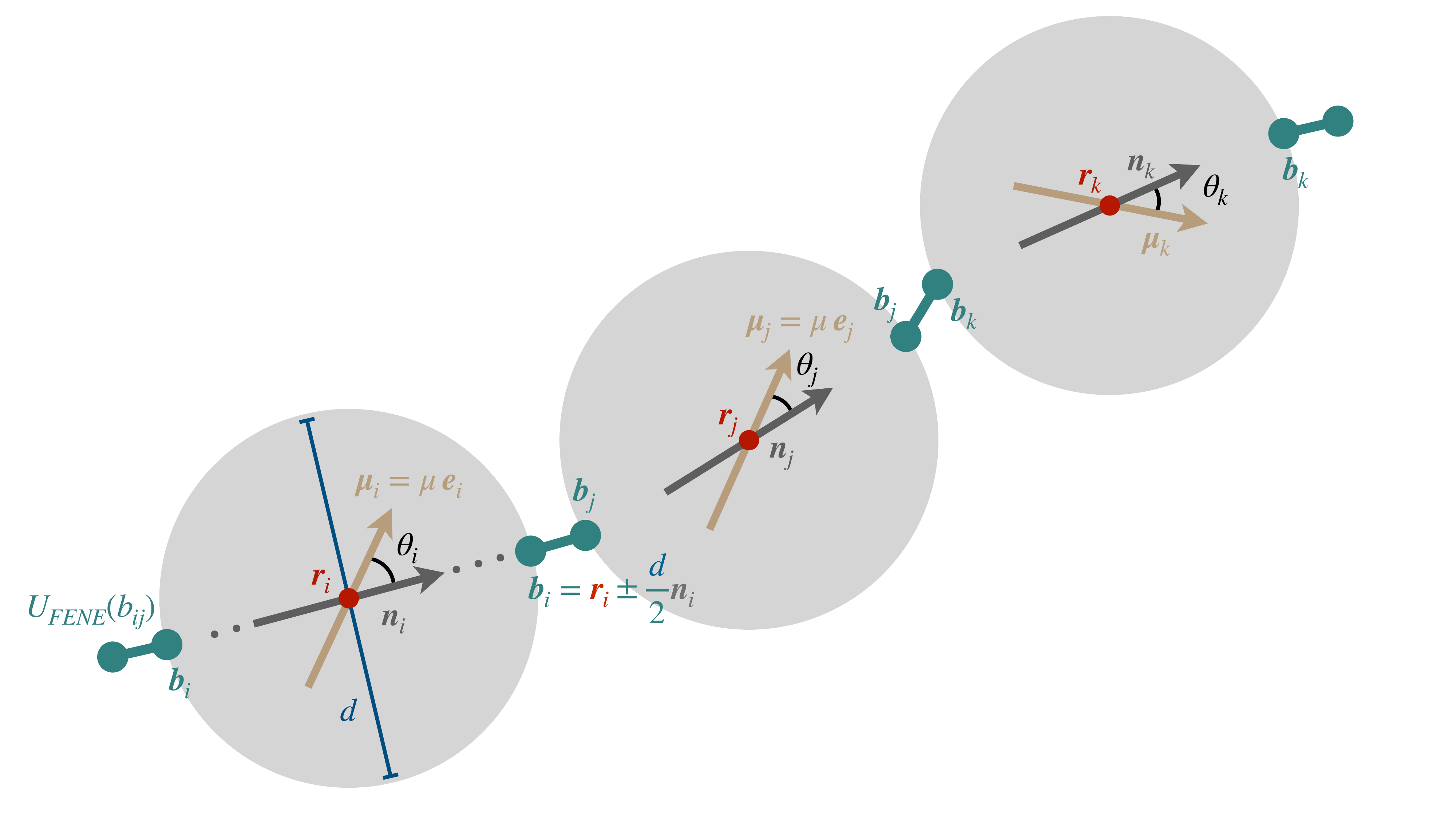}
    \caption{Schematic of the MCP model. Each MNP of diameter $d$, centred at $\bm{r}_i$, has a body-fixed easy axis $\bm{n}_i$ and a magnetic moment $\bm{\mu}_i=\mu\bm{e}_i$, at an angle $\theta_i$ to the easy axis. Neighbouring MNPs are connected by FENE springs, $U_\mathrm{FENE}(b_{ij})$, between the bonding sites $\bm{b}_i=\bm{r}_i\pm(d/2)\bm{n}_i$, located where the easy axis meets the particle surface. In the fixed-point dipole model ($\sigma=\infty$), the moment is fixed along the easy axis, $\theta_i=0$. In the egg model ($\sigma=5$), the moment rotates relative to the easy axis, subject to the anisotropy energy, Eq.~(\ref{eq:U_ani}), so that $\theta_i$ fluctuates. In the ideally magnetizable superparamagnet model ($\sigma=0$), the moment follows the local field in direction and magnitude, and $\bm{n}_i$ only defines the bonding sites.}
    \label{fig:model_schematic}
\end{figure}

An MCP is modelled as a polymer of single-domain MNPs linked by finite extensible nonlinear elastic (FENE) springs, as shown schematically in Fig.~\ref{fig:model_schematic}. For each MNP there is an easy axis represented by the body-fixed unit vector $\bm{n}_{i}$, and a dipole-moment vector $\bm{\mu}_{i} = \mu\bm{e}_{i}$, where $\mu$ is the previously defined magnitude of the dipole moment (the same for all particles), and $\bm{e}_{i}$ is another unit vector. The anisotropy energy is given by
\begin{equation}
    U_\mathrm{ani}(i) = -KV_\mathrm{m}\left(\bm{e}_{i}\cdot\bm{n}_{i}\right)^{2}.
    \label{eq:U_ani}
\end{equation}
Each MNP is modelled as a dipolar sphere with hydrodynamic diameter $d$. Interactions between MNPs on the same and different MCPs contain two terms: magnetic dipole-dipole (dd) interactions; and the solvent-mediated, non-magnetic interactions. The magnetic interaction between particles $i$ and $j$ is given by
\begin{equation}
    U_\mathrm{dd}(i,j) = \frac{\mu_{0}}{4\pi}\left[\frac{(\bm{\mu}_{i}\cdot\bm{\mu}_{j})}{r_{ij}^{3}}-\frac{3(\bm{\mu}_{i}\cdot\bm{r}_{ij})(\bm{\mu}_{j}\cdot\bm{r}_{ij})}{r_{ij}^{5}}\right],
    \label{eq:dip-dip}
\end{equation}
where $\bm{r}_{ij} = \bm{r}_{j} - \bm{r}_{i}$ is the centre-to-centre separation vector, and $r_{ij} = |\bm{r}_{ij}|$ is the corresponding distance. The interaction between an MNP and a uniform magnetic field $\bm{H} = H\bm{z}$ applied in the $z$ direction is given by the Zeeman energy
\begin{equation}
    U_{H}(i) = -\mu_{0}\left(\bm{\mu}_{i}\cdot\bm{H}\right).
    \label{eq:Zeeman}
\end{equation}
The excluded volume and solvophobic interactions for the magnetic colloids are modelled using the Lennard-Jones (LJ) potential
\begin{equation}
    U_\mathrm{LJ}(i,j) = 4\varepsilon_\mathrm{LJ}\left[\left(\frac{d}{r_{ij}}\right)^{12}-\left(\frac{d}{r_{ij}}\right)^{6}\right],
    \label{eq:LJ}
\end{equation}
where $\varepsilon_\mathrm{LJ}$ is the attractive well depth, and $\varepsilon^{*}=\varepsilon_\mathrm{LJ}/k_\mathrm{B}T$ is the reduced attraction strength. For good-solvent conditions, this is replaced by the repulsive Weeks-Chandler-Andersen (WCA) potential,
\begin{equation}
U_\mathrm{WCA}(i,j) =
\left\{
\begin{array}{ll}
4\varepsilon_\mathrm{WCA}\left[\left(\frac{d}{r_{ij}}\right)^{12}-\left(\frac{d}{r_{ij}}\right)^{6}\right] + \varepsilon_\mathrm{WCA} & r_{ij} <    2^{1/6}d, \\
0                                & r_{ij} \geq 2^{1/6}d.
\end{array}
\right.
\label{eq:WCA}
\end{equation}
with $\varepsilon_\mathrm{WCA}=k_\mathrm{B}T$. This purely repulsive case, without an attractive well, is denoted by $\varepsilon^*=0$ in the following.

Each MNP is linked to its two neighbours with FENE springs between virtual body-fixed bonding sites located at $\bm{b}_{i} = \bm{r}_{i} \pm (d/2)\bm{n}_{i}$. The FENE potential is
\begin{equation}
U_\mathrm{FENE}(i,j) = - \frac{1}{2}k_\mathrm{FENE}b_{0}^{2}\ln{\left[1-\left(\frac{b_{ij}}{b_{0}}\right)^{2}\right]},
\label{eq_fene}
\end{equation}
where $k_\mathrm{FENE}$ is the spring constant, $b_{ij} = | \bm{b}_{j} - \bm{b}_{i} |$ is the separation between the bonding sites, and $b_{0}$ is the maximum separation. In the simulations, $k_\mathrm{FENE}=10k_\mathrm{B}T$ and $b_{0}=1.5d$. Bonds cannot break, and the MCP topology is fixed: each MNP is bonded to its two neighbours along the backbone, except at the chain ends. Bonded MNPs are held close to surface-surface contact, and the translational and rotational degrees of freedom of the MNPs are coupled \cite{mostarac2023pre}. The linkers are short compared with the particle size but stretchable and flexible, so that the MCPs are flexible chains. Experimentally, magnetic colloids crosslinked with DNA linkers form rigid, semiflexible, or flexible chains, depending on the linkers and on the strength of the magnetic interactions between the colloids~\cite{2014-byrom}. The bonds are anchored where the easy axes meet the particle surfaces. This is the configuration most compatible with the head-to-tail dipolar ground state, and it therefore maximizes the magnetic response of the MCP. Experimentally, it corresponds to MCPs crosslinked while the particles are aligned by an applied field~\cite{Dreyfus_2005, 2015-bannwarth}, where the linkers are roughly aligned with the easy axes.  

It is worth considering alternative anchoring strategies. For uniaxial anisotropy with $K>0$, the hard directions form the plane perpendicular to the easy axis, so anchoring along a hard direction corresponds to bonds attached at the particle equator. For flexible linkers, neighbouring particles could still rotate into an approximately head-to-tail arrangement, and qualitatively similar behaviour would be expected. For rigid linkers, the head-to-tail dipolar preference, of order $2\lambda k_\mathrm{B}T\approx6k_\mathrm{B}T$ at contact, would compete directly with the anisotropy barrier, $\sigma k_\mathrm{B}T=5k_\mathrm{B}T$, leading to energetically frustrated structures. Randomly placed anchors would interpolate between these cases. Conversely, for anchoring at the easy-axis poles, as here, an effective $K<0$ would turn the plane perpendicular to the easy axis into an easy plane, so that the moments would prefer to lie perpendicular to the backbone and head-to-tail ordering along the chain would be frustrated. These cases are beyond the scope of this work.

\subsection{Magnetic models} \label{sec:methods_magnetic}

The rotational motions of the dipole moments in MNPs with finite anisotropy were simulated using the `egg model' \cite{shliomis1994, pyanzina2025magnetic}. In the laboratory frame, the equations of motion take the form
\begin{subequations}
\begin{eqnarray}
    \frac{d\bm{\mu}_{i}}{dt} &=& \left( \bm{\omega}_{i} + \bm{\omega}_{i}^{\mu} \right) \times \bm{\mu}_{i}, \\
    \bm{\omega}_{i}^{\mu} &=& \frac{1}{\Gamma^{\mu}}\left[ \mu_{0}\bm{\mu}_{i}\times\bm{H}_\mathrm{tot}(i) \right] + \sqrt{\frac{2k_\mathrm{B}T}{\Gamma^{\mu}}}\bm{\xi}_{i}^{\mu},
\end{eqnarray}
\label{eq:egg_model}
\end{subequations}
where $\bm{H}_\mathrm{tot}(i) = \bm{H}_\mathrm{ani}(i) + \bm{H}_\mathrm{dd}(i) + \bm{H}$ is the total magnetic field acting on a particle arising from the anisotropy field, Eq.~(\ref{eq:H_ani}), the sum of the fields due to all other particles (dd interactions), and the applied field. $\bm{\omega}_{i}^{\mu}$ is the angular velocity of the dipole moment relative to the particle body, so that the dipole moment rotates with $\bm{\omega}_{i}+\bm{\omega}_{i}^{\mu}$ in the laboratory frame, $\Gamma^{\mu}$ is a magnetic friction coefficient, and $\bm{\xi}_{i}^{\mu}$ represents the stochastic term acting on the dipole moment and satisfies Eq.~(\ref{eq:stoh_cond}). $\bm{H}_\mathrm{ani}(i)$ is given by:
\begin{equation}
    \bm{H}_\mathrm{ani}(i)
    = -\frac{1}{\mu_{0}\mu}\frac{\partial{U}_\mathrm{ani}(i)}{\partial\bm{e}_{i}}
    = \frac{2K}{\mu_{0}M_\mathrm{sat}}\left(\bm{e}_{i}\cdot\bm{n}_{i}\right)\bm{n}_{i}.
    \label{eq:H_ani}
\end{equation}

The dipole moments in MNPs with infinite anisotropy are constrained to lie along the anisotropy axes $\bm{n}$, and hence there are no additional degrees of freedom and no equivalent of Eq.~(\ref{eq:egg_model}). For the zero-anisotropy case, the ideally magnetizable superparamagnet model described in Ref.~\cite{mostarac2020characterisation} was used. In this model, the magnetic moment is assumed to equilibrate instantaneously with the local total field: its direction follows that field and its magnitude varies according to the corresponding Langevin magnetization curve. The instantaneous moment of particle $i$ was calculated as
\begin{subequations}
\begin{eqnarray}
    \bm{\mu}_{i} &=& \mu_\mathrm{max}L(\alpha_{i})\left[\frac{\bm{H}_\mathrm{tot}(i)}{H_\mathrm{tot}(i)}\right], \\
    \alpha_{i} &=& \frac{\mu_{0}\mu_{\max}H_\mathrm{tot}(i)}{k_{\mathrm{B}}T},
\end{eqnarray}
\label{eq:spm_moment}
\end{subequations}
where $H_\mathrm{tot}(i) =|\bm{H}_\mathrm{tot}(i)|$, $\mu_{\max}$ is the saturation moment, and
\begin{equation}
    L(\alpha)=\coth(\alpha)-\frac{1}{\alpha}
    \label{eq:langevin_function}
\end{equation}
is the Langevin function. Here, $\bm{H}_\mathrm{tot}(i) = \bm{H}_\mathrm{dd}(i) + \bm{H}$ because the anisotropy-field contribution vanishes for $\sigma=0$. This retains the nonlinear magnetic response of the superparamagnetic particles rather than using a linear susceptibility approximation \cite{mostarac2020characterisation, ivanov2001magnetic, elfimova2019static}. By contrast, the finite-anisotropy model retains a fixed moment magnitude while its orientation relaxes relative to the body-fixed easy axis, whereas the infinite-anisotropy model locks the moment to that axis.

For simulations with $\sigma = 0$, the long-range dipole-dipole interactions were calculated using direct summation with two simulation box replicas. This choice was made because in the ideally magnetizable superparamagnet model, every magnetic moment is recomputed at each integration step from the instantaneous local field, meaning that the local dipole moment density can vary, which could cause inaccuracies with more sophisticated Ewald-summation-based or particle-mesh methods. For the finite- and infinite-anisotropy simulations, the dipolar-$\mathrm{P}^{3}\mathrm{M}$ method \cite{2008-cerda-jcp} was used with vacuum boundary conditions, so that comparisons were made with the $\sigma = 0$ case consistently. Note that, when evaluated using single-precision arithmetic, the dipole fields calculated using direct summation with two replicas and the dipolar-$\mathrm{P}^{3}\mathrm{M}$ method agree to within approximately $10^{-6}$. This means that demagnetization fields are present in all our simulations. 

\subsection{Simulation parameters} \label{sec:methods_parameters}

The simulations are mapped to magnetite ($\mathrm{Fe}_{3}\mathrm{O}_{4}$) nanoparticles with magnetic-core diameter $d_\mathrm{m}=15.8~\mathrm{nm}$ and magnetic-core volume $V_\mathrm{m}=\pi d_\mathrm{m}^{3}/6$. The oleic-acid stabilization layer is $2~\mathrm{nm}$ thick so that the steric particle diameter is $d = 19.8~\mathrm{nm}$, and $V_\mathrm{m} = 2.065 \times 10^{-24}~\mathrm{m}^{3}$. The magnetic parameters for magnetite are taken to be $M_\mathrm{sat} = 4.8\times10^{5}~\mathrm{A}~\mathrm{m}^{-1}$ and $K = 10~\mathrm{kJ}~\mathrm{m}^{-3}$. Hence, at temperature $T=298.15~\mathrm{K}$, $\mu = 9.913 \times 10^{-19}~\mathrm{A}~\mathrm{m}^{2}$, $\sigma = 5.016$, and $\lambda = 3.075$. Assuming mass densities of the magnetite core $\rho_\mathrm{core} = 5170~\mathrm{kg}~\mathrm{m}^{-3}$ and oleic-acid shell $\rho_\mathrm{shell} = 895~\mathrm{kg}~\mathrm{m}^{-3}$, the particle mass is $m = 1.247 \times 10^{-20}~\mathrm{kg}$.

Each MCP contained 20 MNPs, and there were 210 MCPs, giving a total of $N = 4200$ MNPs. This chain length was chosen so that conformational measures such as the persistence length (see Fig.~\ref{fig:lp_master}) are meaningful, and it is below the length above which folded conformations become energetically favourable over straight ones~\cite{mostarac2020characterisation}. The dependence of the MCP properties on their length is discussed in Ref.~\cite{mostarac2023pre}. The MCPs were simulated at a volume fraction $\phi = \pi N d^{3}/(6l^{3}) = 0.0005$ in a cubic box with length $l=163.8d$. The simulations were carried out in reduced units and with parameters very close to those above: $d^*=1$; $\sigma = 5$; $\varepsilon^{*} = \varepsilon_\mathrm{LJ} / k_\mathrm{B}T = 0$, $0.5$, $1$, and $2$, where $\varepsilon^*=0$ denotes the purely repulsive WCA case, Eq.~(\ref{eq:WCA}); $\mu^{*} = \sqrt{\lambda} = 1.75$ ($\lambda = 3.0625$) [see Eq.~(\ref{eqn:lambda})]; and $H^{*} = H\sqrt{4\pi\mu_{0}d^{3}/k_\mathrm{B}T} = 0$, $0.5$, $1$, $2$, and $6$. The chosen values of $H^{*}$ correspond to real magnetic field strengths of $0$, $2.898$, $5.796$, $11.59$, and $34.77~\mathrm{kA}~\mathrm{m}^{-1}$, respectively. The Langevin parameter measures the Zeeman energy as compared to the thermal energy, and is given by
\begin{equation}
    \alpha = \frac{\mu_{0}\mu H}{k_\mathrm{B}T} = \mu^{*}H^{*} = 0, 0.875, 1.75, 3.50, 10.5.
\end{equation}
The three anisotropy values studied span the qualitatively different regimes of single-domain magnetite particles, each described by the model appropriate to it. For $\sigma\lesssim3$, the internal relaxation is fast and the particles behave essentially as ideal superparamagnets ($\sigma=0$ model). Above $\sigma\approx10$, the N\'eel time exceeds the Brownian rotation time, and for $\sigma\gtrsim12$ the moment is effectively blocked, so that the fixed-point dipole description applies ($\sigma=\infty$ model)~\cite{raikher2004nonlinear, coffey2012thermal, mostarac2025thermal}; within chain-like structures, dipolar interactions act as an additional effective anisotropy, so that the blocked regime is reached at even lower values of $\sigma$~\cite{zverev2026competing}. For $\sigma\approx5$, neither limiting description is adequate, and thermally activated jump models are at the edge of their validity~\cite{berkov2006langevin, ilg2020dynamics, mostarac2025thermal}, so that the internal magnetic relaxation is best resolved continuously, as in the egg model. At this value, the anisotropy energy $\sigma k_\mathrm{B}T$ is comparable to the head-to-tail dipolar energy at contact, $\approx2\lambda k_\mathrm{B}T\approx6k_\mathrm{B}T$, and to the Zeeman energy ($\alpha\leq10.5$). Intermediate values of $\sigma$ are expected to interpolate between the cases studied.

For the finite-anisotropy simulations ($\sigma=5$), the reduced friction coefficients were $\Gamma^\mathrm{trans}=\Gamma^\mathrm{rot}=10$ and $\Gamma^\mu=1$. In the egg model, the chosen ratio between the friction coefficients corresponds to the ratio between the Debye and Brownian relaxation times of the MNPs. The integration time step was $\delta t^{*}=0.001$. For the fixed-point-dipole simulations ($\sigma=\infty$), the differing parameters were $\Gamma^\mathrm{trans}=\Gamma^\mathrm{rot}=1$ and $\delta t^{*}=0.01$. The $\sigma=0$ simulations used the same translational and rotational friction coefficients and integration time step as the $\sigma=\infty$ simulations. For these particle parameters, $H_\mathrm{ani}$ reaches $33.16~\mathrm{kA}~\mathrm{m}^{-1}$, comparable to the strongest applied field. Throughout, times are reported as elapsed simulation time in units of $t_{0}=d\sqrt{m/k_\mathrm{B}T}\approx34.4~\mathrm{ns}$, which is fixed by the MNP parameters and is the same for all models. The internal magnetic relaxation times are material properties. The Debye time, which characterizes the free rotational diffusion of the magnetic moment, is $\tau_\mathrm{D}=\sigma(1+\alpha_\mathrm{G}^{2})/(\alpha_\mathrm{G}\omega_\mathrm{L})\approx8.6~\mathrm{ns}$, where $\omega_\mathrm{L}=\gamma_{0}H_\mathrm{ani}$ is the Larmor frequency in the anisotropy field, $\gamma_{0}=\mu_{0}\gamma_\mathrm{e}$, with $\gamma_\mathrm{e}=1.76\times10^{11}~\mathrm{s}^{-1}~\mathrm{T}^{-1}$, and $\alpha_\mathrm{G}=0.08$ is the Gilbert damping parameter. The N\'eel time follows from $\tau_\mathrm{D}$ and $\sigma$, giving $\tau_\mathrm{N}\approx0.12~\mu\mathrm{s}$~\cite{raikher2004nonlinear, coffey2012thermal}. The friction coefficients position the Brownian relaxation relative to the Debye time. We choose the ratio $\tau_\mathrm{D}/\tau_\mathrm{B}=\Gamma^{\mu}/\Gamma^\mathrm{rot}=0.1$ to accelerate the Brownian dynamics so that $\tau_\mathrm{B}$ becomes comparable to $\tau_\mathrm{N}$. No specific carrier liquid is implied by these values. The static properties reported here do not depend on this choice, and the kinetics in Section~\ref{sec:res_kinetics} are only compared between state points or with other time scales of the same simulations, so that their ratios do not depend on it either. For the fixed-point-dipole simulations, there are no internal magnetic degrees of freedom to resolve, which allowed a ten times smaller friction and a ten times larger time step.

Each system was first simulated using the fixed-point-dipole model ($\sigma=\infty$). Equilibration was run for \(1\times10^{6}\) integration steps, corresponding to \(t^{*}=1\times10^{4}\) and approximately \(0.344~\mathrm{ms}\) in physical units. Production simulations were then run for at least \(5\times10^{6}\) additional integration steps (\(t^{*}\geq5\times10^{4}\), or at least \(1.72~\mathrm{ms}\)); the longest production trajectories comprised \(1\times10^{7}\) steps (\(t^{*}=1\times10^{5}\), or approximately \(3.44~\mathrm{ms}\)). Configurations were recorded every \(5\times10^{4}\) integration steps. Subsequently, $\sigma=5$ and selected $\sigma=0$ simulations were initialized from the corresponding fixed-point-dipole trajectories at the last retained time point (see Section~\ref{sec:res_kinetics}) and continued for 100 recorded configurations. For $\sigma=5$, the configurations were separated by $5\times10^{4}$ integration steps ($\delta t^{*}=0.001$, approximately $1.72~\mu\mathrm{s}$), giving $t^{*}\approx5\times10^{3}$, or approximately $0.17~\mathrm{ms}$, in total; the $\sigma=0$ simulations used the integration parameters of the $\sigma=\infty$ simulations given above.

\subsection{Simulation analysis} \label{sec:methods_analysis}

All analysis routines were implemented using \emph{Pressomancy-toolbox} \cite{stekajack_pressomancy_toolbox}, an analysis extension library in the \emph{Pressomancy} package which leverages the \emph{NumPy} \cite{harris2020array} and \emph{igraph} \cite{igraphcite} packages. Static structure factors were calculated using the \emph{EspressoSq} library \cite{stekajack_espressoSq}. Voronoi tessellation was performed using the functionality provided in the \emph{pyscal} analysis module \cite{menon2019pyscal}, built on top of the \emph{Voro++} library \cite{rycroft2009voro}. Fits to the simulation data were performed using the \emph{SciPy} package~\cite{virtanen2020scipy}. All plots were produced using the \emph{Matplotlib} package \cite{Hunter2007}. Simulation snapshots were prepared using \emph{VMD} \cite{HUMP96}.

\section{Results and Discussion} \label{sec:results}

In a conventional ferrofluid containing independent spherical particles, sufficiently strong dipole-dipole interactions and an applied magnetic field lead to the formation of clusters with various topologies~\cite{1993-weis, 2006-klokkenburg}. Cluster formation and topology affect the magnetic response of the ferrofluid; in particular, chain-like clusters enhance the initial magnetic susceptibility~\cite{2013-kantorovich-prl, klokkenburg2008magnetization}. It is therefore expected that suspensions of pre-assembled chains of MNPs such as MCPs should exhibit superior magnetic response as compared to typical ferrofluids. Moreover, it is reasonable to expect clustering at lower concentration, dipole-dipole interaction strength, and applied field strength since some degree of clustering is `hard wired' into the system. The structures of clusters of MCPs have to respect the constraints of the chemical cross-linkers, and so there should be some qualitative differences in structure as compared to conventional ferrofluids.

The results are organized as follows. Self-assembly is visualized using simulation snapshots in Section~\ref{sec:res_visual}. The kinetics of self-assembly are addressed briefly in Section~\ref{sec:res_kinetics}. The static structure factor is used in Section~\ref{sec:res_scattering} to provide some structural characterization, and to set out what could be observed experimentally. The interior structure of MCP clusters is characterized using Voronoi tessellations in Section~\ref{sec:res_voronoi}. All results in these sections are for $\sigma=5$ systems, except where noted otherwise. Finally, in Section~\ref{sec:res_anisotropy}, the main effects of finite magnetic anisotropy are illustrated using selected comparisons with systems with $\sigma = 0$ and $\sigma = \infty$.

\subsection{Visualization of self-assembly} \label{sec:res_visual}

\begin{figure}[!ht]
    \centering
\includegraphics[width=\linewidth]{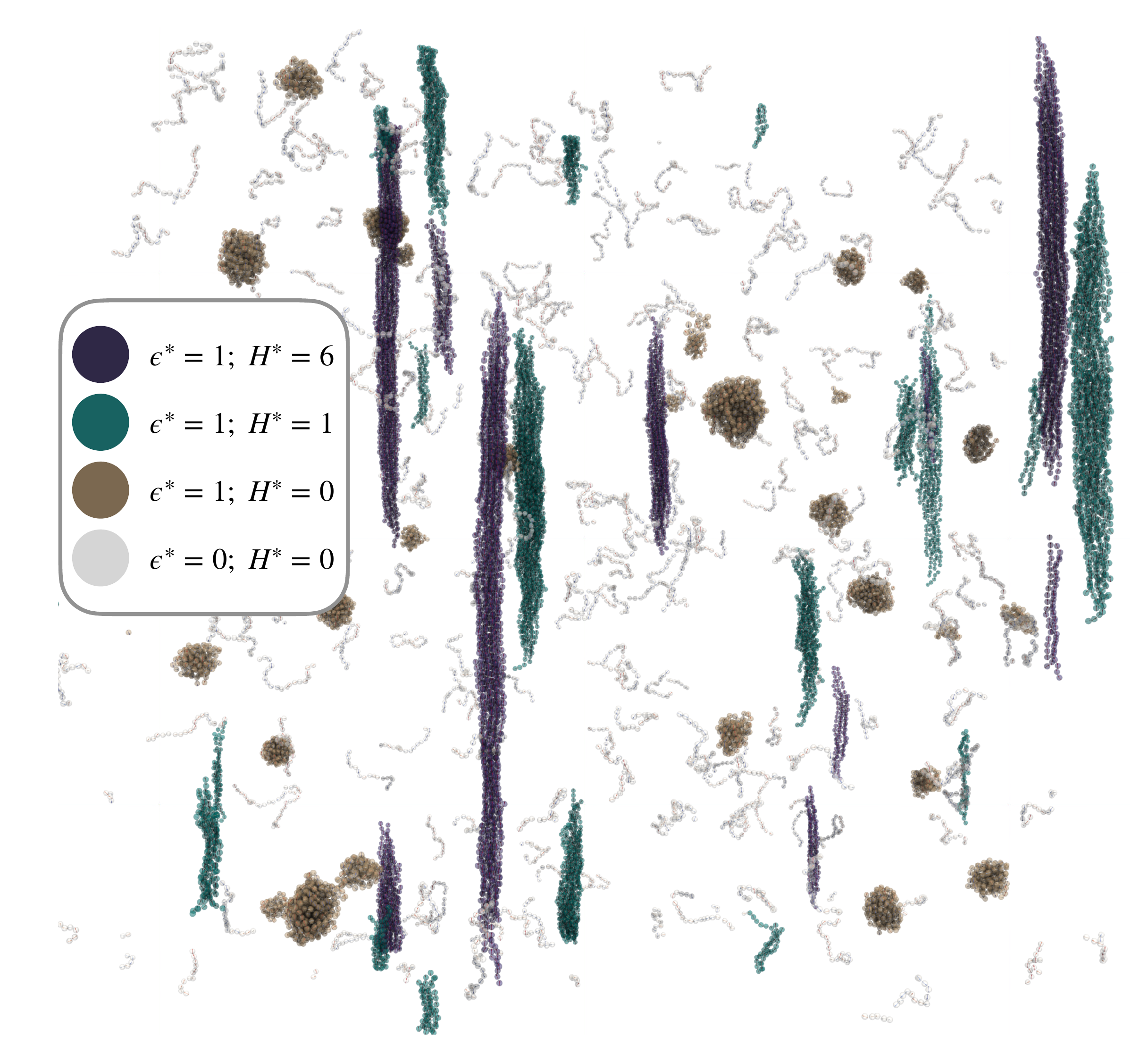}
    \caption{Visualization of the self-assembled structures (clusters) formed in suspensions of MCPs with $\sigma = 5$, applied fields $H^{*} = 0$, $1$, and $6$, and isotropic central attraction strengths $\varepsilon^{*}$. The colour coding is provided in the legend. The figure is a composite of images from separate simulations and provides an overview and comparison of the typical structures formed. Each MNP is shown with a sphere equal to the steric diameter $d$. The orientations of the dipole moments are shown with a colour mapping from red meaning aligned with the applied field to blue meaning perpendicular to the applied field.} 
     \label{fig:struct_overview}
\end{figure}

Fig.~\ref{fig:struct_overview} shows an overview of the structures formed in suspensions of MCPs with varying strengths of the isotropic central attractions ($\varepsilon^{*}$) and the applied field $H^{*}$. At $H^{*} = 0$, the primary driving force for self-assembly is the central attraction, and increasing $\varepsilon^{*}$ favours densely packed globular structures. Increasing $H^{*}$ aligns the dipole moments and, due to the energetically favourable head-to-tail arrangement, leads to elongation of the clusters. Simultaneously, the clusters grow larger, meaning more MNPs or MCPs per cluster, stabilized by the well-known zippering of oriented chains of magnetic particles \cite{laskar2009experimental, heinrich2011dynamics}. The relative magnetic-to-attractive energy scale can be expressed through the ratio of the single-particle Zeeman energy and the attractive-well depth:
\begin{equation}
    \mathcal{R}=\frac{\alpha}{\varepsilon^{*}}.
\end{equation}
For the clustered state points with $\varepsilon^{*} > 0$, the morphology changes sharply near $\mathcal{R} = 1$: $\mathcal{R} < 1$ favours approximately globular clusters, whereas $\mathcal{R} > 1$ favours elongated clusters aligned with the field. This crossover is especially clear in the shape-anisotropy collapse shown in Supplementary Fig. 1.

In a conventional ferrofluid, the Langevin susceptibility $\chi_\mathrm{L}$ is often used as a practical measure of the tendency of MNPs to aggregate:
\begin{equation}\label{eq:chiL}
    \chi_\mathrm{L} = \frac{N\mu_{0}\mu^{2}}{3l^{3}k_\mathrm{B}T} = 8\phi\lambda.
\end{equation}
While no universal clustering threshold parameter exists, $\chi_\mathrm{L}= 3$ is considered the limit of Weiss theory where strong dipolar correlations become important \cite{ivanov2018theory}. For dilute dipolar fluids, the onset of pronounced zero-field chain formation is often associated with dipolar coupling strengths $\lambda \agt 4$ \cite{weis1993chain}. On this basis, $\phi \alt 0.1$ constitutes a dilute, weakly interacting magnetic fluid regime. For $\lambda \approx 1$, a modified mean-field theory can be used to capture the equilibrium magnetization of ferrofluids up to $\phi \simeq 0.2$ \cite{ivanov2001magnetic}. For higher values up to $\lambda \leq 5$, a good agreement can be obtained by extending mean field theory with the chain formation model, up to $\phi \simeq 0.05$. Taken together, it is reasonable to assume that no self-assembly should occur below $\chi_\mathrm{L} \simeq 1.2$ without a magnetic field applied. Moreover, this expectation should hold even with an applied magnetic field for $\lambda = 3$ \cite{ivanov2004aggregation}.

The estimates above apply to suspensions of independent MNPs. For the present system, $\lambda \simeq 3$ and $\phi = 0.0005$ give $\chi_\mathrm{L} \simeq 0.012$, well below the values associated with pronounced aggregation of free dipolar particles. In the idealized limit of perfectly straight, fully aligned MCPs containing $M = 20$ MNPs, the corresponding effective susceptibility scales as $\chi_\mathrm{L}^{\mathrm{MCP}} = M\chi_\mathrm{L} \simeq 0.24$~\cite{10.1039/c5sm00172b, Camp_2023}. This is the central distinction from a conventional ferrofluid: the pre-assembled MCP structure mediates collective assembly even when the underlying single-MNP susceptibility is small. Nevertheless, $\chi_\mathrm{L}^{\mathrm{MCP}}$ remains below the approximate free-particle aggregation threshold discussed above. Thus, the main simulations probe how central attraction and applied magnetic fields act on this connected architecture in a regime where the corresponding suspension of independent MNPs would not aggregate through magnetic interactions alone.

Simulation snapshots comparing MCP homopolymers and a Stockmayer fluid at $\chi_\mathrm{L} \simeq 2$ are provided in Supplementary Fig. 2. There, it can be seen that a Stockmayer fluid does not form aggregates at $H^{*} = 2,\varepsilon^{*} = 1$, whereas MCP homopolymers form clusters already for $H^{*} = 0.5,\varepsilon^{*} = 0.5$. Related simulations show that MCP-like polymers form smaller and more compact aggregates than the corresponding Stockmayer fluids \cite{novak2019}. This comparison isolates the role of polymer connectivity: it enhances the magnetic response of the building blocks while restricting the independent rearrangement of the constituent MNPs during aggregation because they remain bonded within the MCP chains.

\subsection{Self-assembly kinetics} \label{sec:res_kinetics}

\begin{figure}[bth]
    \centering
\subcaptionbox{\label{fig:kinetics_exp_eps1_0}}{\includegraphics[width=0.49\linewidth]{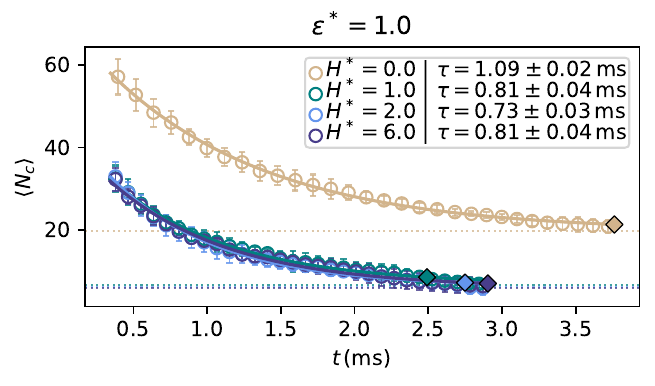}}
\subcaptionbox{\label{fig:kinetics_exp_eps2_0}}{\includegraphics[width=0.49\linewidth]{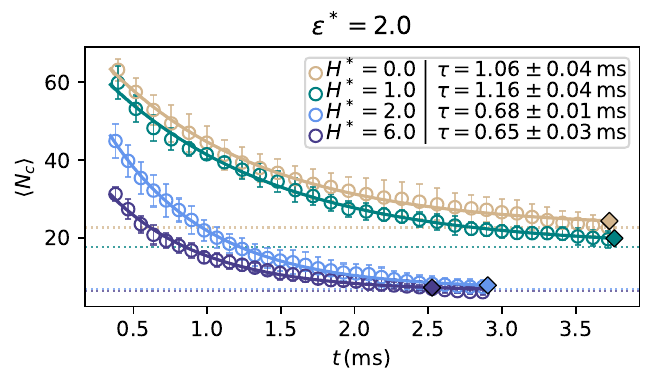}}
\subcaptionbox{\label{fig:kinetics_linear_eps1_0}}{\includegraphics[width=0.49\linewidth]{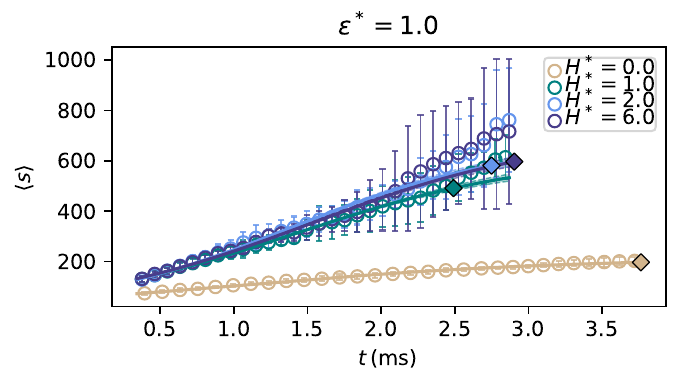}}
\subcaptionbox{\label{fig:kinetics_linear_eps2_0}}{\includegraphics[width=0.49\linewidth]{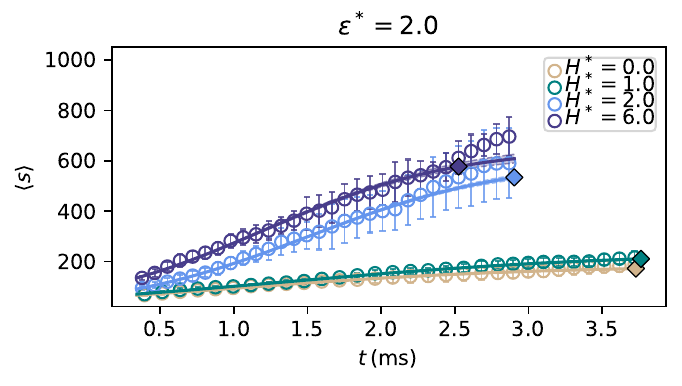}}
    \caption{Time evolution of the cluster size, $\langle s(t)\rangle$, and cluster number, $\langle N_c(t)\rangle$, for $\varepsilon^{*} =1$ and $2$. Colours denote the applied field $H^{*}$. Symbols show the binned simulation data such that there are 30 points per system; error bars represent the standard deviation over eight independent simulation runs. Solid curves in (a) and (b) show exponential fits $\langle N_c(t) \rangle = N_c(\infty) + A\exp(-t/\tau)$, with the corresponding curves $\langle s(t)\rangle = N / \langle N_c(t)\rangle$ shown in (c) and (d), where $N$ is the total number of MNPs. Fits were performed on unbinned data. Shaded regions with dashed boundaries are shown to indicate the $95\%$ confidence intervals for the fits. Note that the confidence intervals are tight and so cannot be seen for some parameter combinations. The dotted lines in the panels (a) and (b) show the fitted value of $N_c(\infty)$. Diamonds mark the latest statistically consistent time point. Values of $\tau$ and their $95\%$ uncertainties are given in the legends. Note that the $x$-axis reports absolute simulation time, including the equilibration period.}
    \label{fig:kinetics}
\end{figure}

To assess the kinetics of self-assembly, Fig.~\ref{fig:kinetics} shows the ensemble-averaged MCP cluster size (number of MNPs per cluster) $\langle s(t)\rangle$ and the number of MCP clusters $\langle N_c(t)\rangle$ as functions of time. Here, angular brackets denote averages over independent simulation runs at fixed times. Clusters were identified using a spherical distance cut-off algorithm with a radius of $1.47d$. This value corresponds to the average position of the first local minimum of the radial distribution function of the MNPs, which corresponds to the first coordination shell. Note that since the longest single-particle magnetic relaxation time in this work is more than three orders of magnitude shorter than the translational aggregation times, as can be seen in Fig.~\ref{fig:kinetics}, the magnetic degrees of freedom remain in quasi-equilibrium during aggregation, consistent with timescale-separated descriptions of coupled Brownian and N{\'e}el relaxation~\cite{berkov2006langevin, ilg2020dynamics}. In this regime, magnetic anisotropy does not constitute an independent control parameter for $\langle N_c(t)\rangle$ and $\langle s(t)\rangle$. This is consistent with recent results for pairs of superparamagnetic particles, whose dipolar attraction and aggregation do not depend on the magnetic anisotropy~\cite{durhuus2026dipolar}. Consequently, even though the data shown in Fig.~\ref{fig:kinetics} are based on the $\sigma=\infty$ system, the results are representative of the $\sigma=5$ system too.

Fig.~\ref{fig:kinetics} (a) and (b) show $\langle N_{c}(t)\rangle$ and exponential decay fits of the form $N_{c}(\infty) + A\exp{\left(-t/\tau\right)}$. The agreement between the data and the exponential fits suggests that MCPs self-assemble into a small number of large clusters at long times, with the number of clusters decreasing with increasing field strength. Simple models of ferrofluids predict an equilibrium distribution of clusters which decays exponentially with cluster size \cite{teixeira2000effect, wang2002molecular}. Earlier simulation studies on suspensions of MCP homopolymers similarly show an exponential decay of the cluster size \cite{2018-novak}. Furthermore, it has been reported that in systems similar to suspensions of MCP homopolymers, large clusters can actually split into smaller ones if a very strong magnetic field is applied \cite{zverev2021}. Nonetheless, it is important to stress that just because the exponential decay model fits well with the data, it does not mean that this is the correct model. An alternative, physically motivated description, the Smoluchowski model of aggregation kinetics~\cite{sonntag1987coagulation, duncan2006aggregation}, is compared with the exponential model in Section~3 of the Supplementary Information and Supplementary Table~1. It describes the early stage of aggregation, up to the point at which the number of clusters has halved, but not the slow late-stage decrease towards a finite value, which is also seen in experiments on conventional chain-forming suspensions of MNPs~\cite{shahrivar2017aggregation, darras2016ribbons}. It is possible that the clusters would further aggregate into one, perhaps percolating structure. For the simulation parameters explored in this work, no percolating structures were observed on the simulation time scale, although it could happen with stronger fields and/or at higher concentrations. The percolation transition, and the necessary finite-size scaling required to characterize it, are beyond the scope of the current work.

Fig.~\ref{fig:kinetics} (c) and (d) show $\langle s(t)\rangle$. With both $\varepsilon^{*} = 1$ and $\varepsilon^{*} = 2$, the average cluster size increases roughly linearly with time without a plateau. However, the data here can have quite large error bars due to the small numbers of clusters, and it is hard to make any definitive claims. Since the confidence intervals on the exponential decay model in panels (a) and (b) are quite tight, panels (c) and (d) also include plots of the function $N/\langle N_c(t)\rangle$ with the denominator given by the exponential fit described above; the parameters have not been adjusted. The asymptotic behaviour is determined from $\langle N_c(t)\rangle$ in panels (a) and (b); in panels (c) and (d), the relevant comparison is with the model prediction. At long simulation times, and particularly for strong applied magnetic fields, the measured cluster size deviates from this assumed model. Some of the clusters, particularly for strong applied magnetic fields, are large and long. In the finite simulation box with periodic boundary conditions, such clusters may interact with their periodic images leading to artificial stabilization and an increase in the apparent cluster size, while the decrease in cluster number remains well described by the exponential model. Therefore, this deviation is interpreted as the onset of a practical finite-size limit. The latest configuration that can be retained was determined with a residuals-based analysis of the deviation between $\langle s(t)\rangle$ and the model prediction, described in Section~3 of the Supplementary Information. The diamond symbols in Fig.~\ref{fig:kinetics} mark these time points; later configurations were excluded from further analysis. Since each MCP contains 20 MNPs, the average number of MCPs per cluster is $\langle s\rangle/20$: at the latest retained time points, clusters contain on average about 10 MCPs in the globular states and about 25--30 MCPs in the rope-like states.

Across all panels in Fig.~\ref{fig:kinetics}, both fitted kinetic descriptions (exponential decay and the Smoluchowski model presented in the Supplementary Information) indicate the same two kinetic regimes depending on simulation parameters: slowly merging states with $(\varepsilon^{*} = 1, H^{*} = 0)$, $(\varepsilon^{*} =2, H^{*} = 0)$, and $(\varepsilon^{*} = 2, H^{*} = 1)$; and faster merging states comprising the remaining parameter combinations. For a given value of $\varepsilon^{*}$, there is a threshold magnetic field that favours rapid growth of rod-like clusters aligned with the field. This is likely due to the enhanced probability of MNPs approaching one another in the ground-state, head-to-tail arrangement. This shared grouping is consistent with field-assisted aggregation and a threshold-like change in the kinetics. In summary, MCP suspensions undergo irreversible self-assembly, which at long times should be diffusion limited. Here, irreversible means that clusters, once formed, do not break up on the simulated time scales, so the cluster-size distribution is set by the aggregation kinetics. This does not imply that the internal structure of the clusters is kinetically arrested or that it is not in a steady state. The interaction strengths are moderate ($\varepsilon^*\leq2$, $\lambda\simeq3$), and, as shown in Section~\ref{sec:res_anisotropy}, MCPs can and do rearrange within already formed clusters. The structural and single-chain observables analysed below do not change significantly over approximately the second half of the retained trajectories. As shown in Supplementary Fig.~3, after a merger, the conformations of the MCPs return to a steady state within $\approx0.4$~ms for all clustering states ($\varepsilon^{*}=1$ and $2$), 5--19 times faster than the mean time between cluster mergers at the last retained time points marked in Fig.~\ref{fig:kinetics}.

\subsection{Structural analysis by scattering} \label{sec:res_scattering}

Scattering is a powerful way to characterize the structures of polymer-like macromolecules. In addition to providing structural information, the corresponding static structure factor is also related to thermodynamic properties~\cite{1994-grosberg, 2002-frenkel}. The static structure factor was calculated directly from the simulation configurations using the formula
\begin{equation}
S(\bm{q})=
\frac{1}{N}
\left\langle
 \left[\sum_{i=1}^{N}\sin{(\bm{q}\cdot\bm{r}_{i})}\right]^{2}
+\left[\sum_{i=1}^{N}\cos{(\bm{q}\cdot\bm{r}_{i})}\right]^{2}
\right\rangle,
\end{equation}
where $\bm{q}$ is the scattering wave vector, $N$ is the total number of MNPs, and $\bm{r}_{i}$ is the position of particle $i$. The wave vectors were commensurate with the periodic boundary conditions and given by $\bm{q} = (2\pi/l)(n_{x},n_{y},n_{z})$ where $n_{x}$, $n_{y}$, and $n_{z}$ are integers. The angular brackets denote the configurational ensemble average over sampled simulation snapshots. This total MNP structure factor contains both intra- and inter-MCP correlations. $S(\bm{q})$ was computed in two forms: one with an average over all wave vectors with equal magnitude $q = |\bm{q}|$; and one with the wave vector confined to the $xy$ plane, denoted $S(q_{xy},q_z=0)$ and analysed as a function of the magnitude $q_{xy}=(q_x^2+q_y^2)^{1/2}$ of the in-plane wave vector.

\begin{figure}[bth]
    \centering
\subcaptionbox{\label{fig:Sq_FINITE_full_eps1}}{\includegraphics[width=0.49\linewidth]{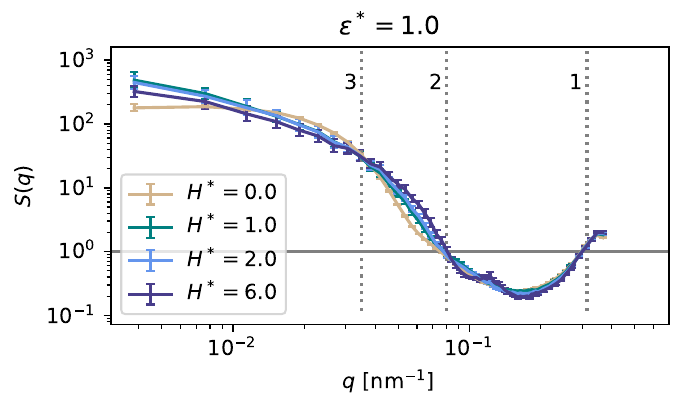}}
\subcaptionbox{\label{fig:Sq_FINITE_full_eps2}}{\includegraphics[width=0.49\linewidth]{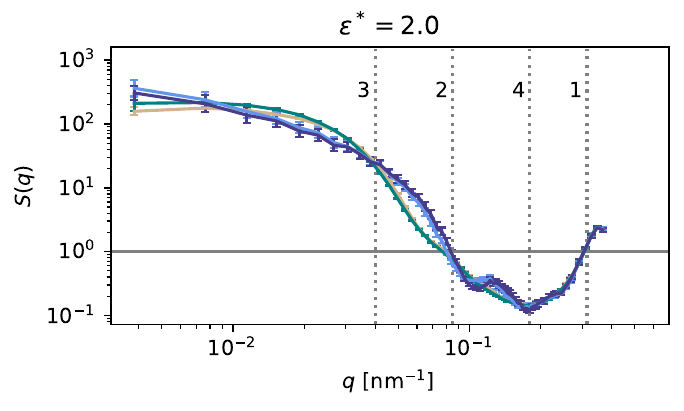}}
\subcaptionbox{\label{fig:Sq_FINITE_xy_eps1}}{\includegraphics[width=0.49\linewidth]{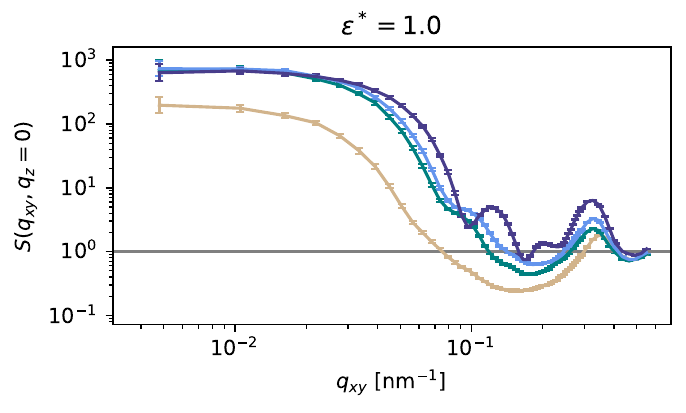}}
\subcaptionbox{\label{fig:Sq_FINITE_xy_eps2}}{\includegraphics[width=0.49\linewidth]{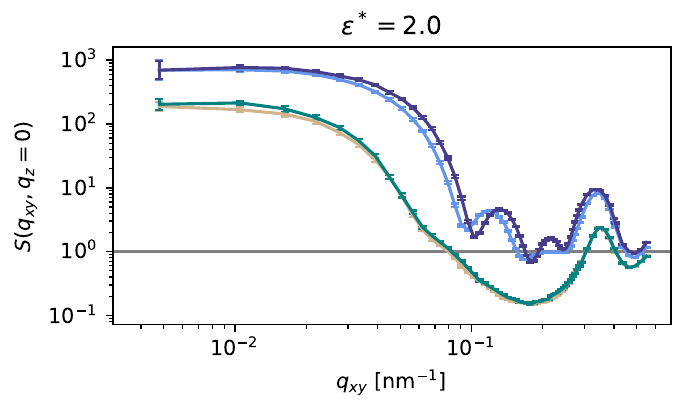}}

    \caption{Comparison of static structure factors $S(q)$ of MCP suspensions with $\sigma = 5$ as a function of $\varepsilon^{*}$ and $H^{*}$. Panels (a) and (b) show the isotropically averaged $S(q)$; panels (c) and (d) show $S(q_{xy},q_z=0)$, with the wave vectors in the $xy$ plane, as a function of their magnitude $q_{xy}$. The colours provided in the legend relate to the strength of the applied magnetic field. Panels (a) and (c) correspond to $\varepsilon^{*} = 1$; panels (b) and (d) correspond to $\varepsilon^{*} =2$. Error bars denote the $95\%$ confidence interval of the log-space mean of binned structure-factor values ($t$-interval, back-transformed to linear scale). Vertical grey dotted lines indicate the boundaries between different regions of interest; see the main text. The horizontal grey solid line denotes $S(q) = 1$.}
    \label{fig:master_Sq}
\end{figure}

Figure \ref{fig:Sq_FINITE_full_eps1} and \ref{fig:Sq_FINITE_full_eps2} show the isotropically averaged $S(q)$ for MCP homopolymers with various values of $\varepsilon^{*}$ and $H^{*}$. The features at $q \agt 0.3~\mathrm{nm}^{-1}$ (to the right of line 1) are the same for all systems, and are due to the internal structures of the MCPs on the corresponding length scale $2\pi/q \simeq 20~\mathrm{nm}$. This is consistent with the nearest-neighbour particle scale, since $2\pi/d \simeq 0.314~\mathrm{nm}^{-1}$ for $d \simeq 20~\mathrm{nm}$. Changes in cluster structure should be apparent at lower values of $q$. Between lines 1 and 2, increasing $\varepsilon^{*}$ deepens the minimum in $S(q)$, while increasing $H^{*}$ leads to additional features within it that signal ordering on intermediate length scales. The characteristic $q$ value associated with line 2 shifts to lower $q$ with increasing central attraction strength: the corresponding real-space scale increases from approximately $40~\mathrm{nm}$ under the good-solvent conditions ($\varepsilon^{*}=0$) shown in Supplementary Fig.~4, to approximately $75$--$80~\mathrm{nm}$ for $\varepsilon^{*}=1$ and $2$. For $\varepsilon^{*}=2$, field-dependent structural differences are also apparent between lines 2 and 4, including features corresponding to length scales of approximately $30$--$50~\mathrm{nm}$. These features reflect internal structural differences accompanying the transition from predominantly globular clusters to elongated, approximately cylindrical clusters.  Structure factors corresponding to $\sigma=\infty$ systems are shown in Supplementary Fig.~5. Given this, an interpretation of the results is as follows. Focusing on the region between lines 1 and 3, and with $\varepsilon^{*} = 1$, $H^{*} = 0$ leads to globular clusters, while $H^{*} = 1$, $2$, and $6$ lead to rope-like clusters with increasing internal structure. With $\varepsilon^{*} = 2$, the system crosses over more sharply from globular clusters ($H^{*} = 0$ and $1$) to rope-like clusters ($H^{*} = 2$ and $6$). This separation is particularly clear between lines 3 and 2, where the profiles form two groups, $H^{*}=0,1$ and $H^{*}=2,6$. This region corresponds to real-space scales of approximately $80$--$180~\mathrm{nm}$ for $\varepsilon^{*}=1$ and $75$--$160~\mathrm{nm}$ for $\varepsilon^{*}=2$, comparable to the transverse dimensions of the clusters.

These interpretations are supported by analysing $S(q_{xy},q_z=0)$, \textit{i.e.}, with the wave vectors confined to the $xy$ plane (perpendicular to the applied field); the results are shown in Fig.~\ref{fig:Sq_FINITE_xy_eps1} and \ref{fig:Sq_FINITE_xy_eps2}. These functions highlight the ordering within the clusters, since the volume fraction is so low that there should not be any ordering between the clusters. With $\varepsilon^{*} = 1$ the boundary delineating the two structural regimes is between $H^{*} = 0$ and $1$, and with $\varepsilon^{*} = 2$ it is between $H^{*} = 1$ and $2$. These results reflect the balance between the central attraction favouring globular clusters and the Zeeman interaction favouring rope-like clusters.

\subsection{Structural analysis by Voronoi tessellation} \label{sec:res_voronoi}

The internal structures of crystalline and amorphous systems can be characterized using Voronoi tessellation \cite{wang2022atomic}. This approach is typically used to identify the local coordination structure by counting the number of faces of the Voronoi polyhedra surrounding a particle. In addition, it is a very convenient and consistent way to characterize an effective cell volume per particle, and hence the porosity of a cluster. Based on Voronoi tessellation, the mean Voronoi-cell volume, $V_\mathrm{cell}$, per MNP was calculated as a function of the applied magnetic field and central attraction strength. The average was taken over the MNPs belonging to identified clusters in the final configurations of the eight independent simulations. Since all MNPs have the same volume, changes in the mean Voronoi-cell volume directly represent changes in the mean empty volume per MNP over and above the constant MNP volume. The values are shown in Table~\ref{tbl::avg_vor_vol}, where the key insight is that as the strength of the applied field increases, so does the volume around MNPs inside MCP clusters. In fact, applying a saturating magnetic field can double the mean volume of the Voronoi polyhedra surrounding MNPs inside clusters. Were these volumes to correspond to strictly spherical cells, this would correspond to a roughly $25\%$ increase in cell radius. This might be relevant for micro-fluidics applications or any applications where porosity is relevant. More importantly, we think this is a key mechanism that allows MCP clusters to have a strong magnetic response, which is a point we will come back to a little further in the discussion.

\begin{table}[h]
\centering
\begin{tabular}{c c c c c}
\hline
$\varepsilon^{*}$ & $H^{*} = 0$ & $H^{*} = 1$ & $H^{*} = 2$ & $H^{*} = 6$ \\
\hline
1.0 & 3.91 & 5.81 & 6.19 & 7.19 \\
2.0 & 3.55 & 3.53 & 7.03 & 7.91 \\
\hline
\end{tabular}
\caption{Mean Voronoi-cell volume per MNP, $\langle V_\mathrm{cell}\rangle/d^{3}$, computed over the MNPs in the identified self-assembled MCP clusters.}
\label{tbl::avg_vor_vol}
\end{table}

\begin{figure}[t]
    \centering
\subcaptionbox{}{\includegraphics[angle=90,width=\linewidth]{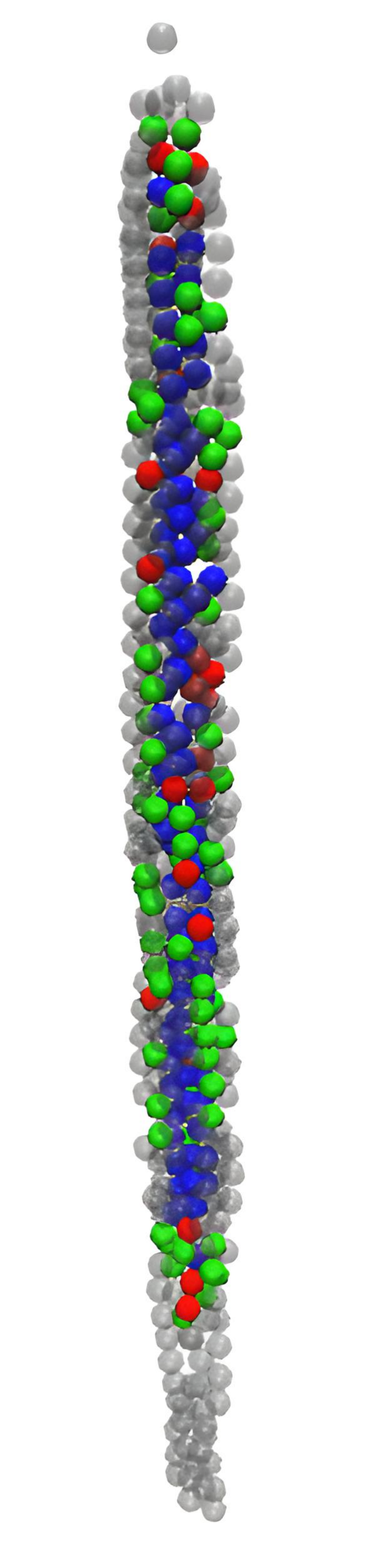}}
    \caption{Simulation snapshot of a self-assembled MCP rope-like cluster in a system with $\varepsilon^{*} = 2$ and $H^{*} = 6$. Particles are coloured according to the polyhedra type attributed by Voronoi tessellation, and classified into four groups: core particles are blue; shell particles are green; intermediate particles are red; and surface-layer particles are grey (with low opacity). Spheres are shown with diameter $d$.}
    \label{fig:voronoi_tagged}
\end{figure}

Voronoi tessellation revealed distinct structural motifs within the self-assembled MCP clusters. In terms of coordination numbers, MNPs in MCP clusters can have up to 15 neighbours (within the $1.47d$ cut-off distance) which is representative of densely packed structures. Importantly, despite the fact that MCPs self-assemble into well-defined clusters, the static structure factors showed nothing resembling Bragg peaks. Hence, the internal structure is not crystalline. Each Voronoi cell is a convex polyhedron with a number of vertices ($V$), edges ($E$), and faces ($F$). Given the numbers of neighbours, each value should be of order $10$. Remarkably, as few as six sets of values \([V,E,F]\) were found to classify the Voronoi polyhedra into four distinct groups, as follows
\begin{itemize}
    \item $[V,E,F] \in \{[24,36,14],[22,33,13]\}$, found with probabilities of approximately $0.20$ and $0.16$, respectively, describe the local environment of a particle in the `core' of the cluster.
    \item $[V,E,F] \in \{[16,24,10],[18,27,11]\}$, both found with a probability of approximately $0.15$, describe the local environment of a particle in a `shell' layer around the cluster core.
    \item $[V,E,F] = [20,30,12]$, found with a probability of approximately $0.12$, describes the local environment of an `intermediate' particle between the core and shell groups.
    \item All other values correspond to surface-layer particles with pathologically large Voronoi cell volumes.
\end{itemize}
Figure \ref{fig:voronoi_tagged} shows a simulation snapshot of a rope-like cluster from a simulation with $\varepsilon^{*} = 2$ and $H^{*} = 6$, with core particles, shell particles, intermediate particles, and surface-layer particles coloured according to this classification scheme. By eye, core particles are strongly localized along the axis of the cluster, shell particles clustered with one another off the central axis, intermediate particles are isolated from one another, and the surface-layer particles are not surrounded by neighbours. Note that $[V,E,F]$ in general does not map uniquely to convex polyhedra, and even if they do, the polyhedra here would not be regular polyhedra. The polyhedra that are characteristic of the $[V,E,F]$ sets found here can broadly be grouped into truncated-octahedra, hendecagonal prisms, dodecahedra, truncated triangular prisms, and octagonal prisms, in order of decreasing face number from 14 to 10. The 13-faced polyhedra could also correspond to a truncated hendecagonal pyramid. Despite this degeneracy, the $[V,E,F]$ sets are sufficient to distinguish the layered structures within self-assembled MCP clusters, as explained below.

\begin{figure}[!ht]
    \centering
{\includegraphics[width=0.5\linewidth]{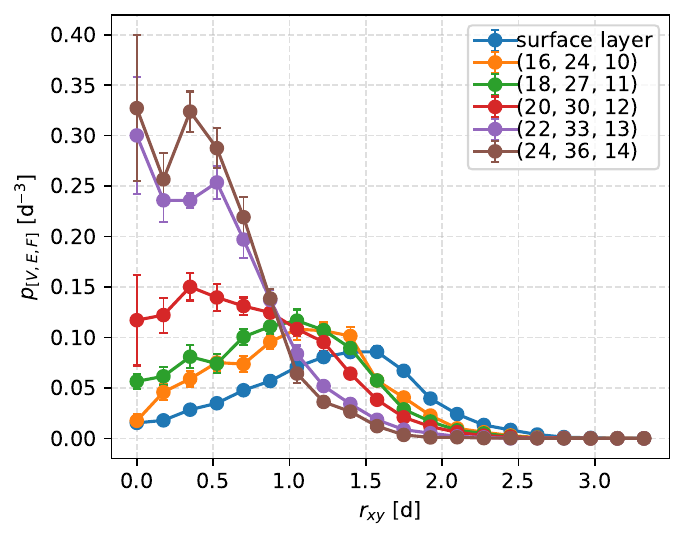}}
    \caption{Normalized cylindrical radial-density profiles for clusters formed in an MCP suspension with $\sigma=5$ MNPs, at $\varepsilon^{*}=2$ and $H^{*}=6$. Each curve represents either one of the persistent characteristic Voronoi polyhedral motifs, identified by its $[V,E,F]$ topology, or surface-layer particles. Curves show the mean over eight independent simulations, with error bars indicating the standard error of the mean. The profiles are normalized as defined in the text. Distances are reported in units of $d$, and $p_{[V,E,F]}$ in units of $d^{-3}$.}
    \label{fig:voronoi_layering}
\end{figure}

The correspondence between the $[V,E,F]$ sets and the layering structure within an MCP cluster can be seen from the normalized cylindrical radial-density profiles $p_{[V,E,F]}(r_{xy})$, where $r_{xy}$ is the in-plane distance from the central axis of the cluster. This is illustrated in Fig.~\ref{fig:voronoi_layering} for a cluster from a system with $\varepsilon^{*} = 2$ and $H^{*} = 6$. For each cluster $C$, a single cylindrical axis parallel to $z$ was defined through the cluster-wide transverse centre $(x_C,y_C)$, where $x_C=|C|^{-1}\sum_{j\in C}x_j$ and $y_C=|C|^{-1}\sum_{j\in C}y_j$, and $|C|$ is the number of MNPs in cluster $C$. The transverse distance of particle $j$ was then $r_{xy,j}=[(x_j-x_C)^2+(y_j-y_C)^2]^{1/2}$. Each cluster was divided into slabs of thickness $\Delta z=d$; the same cluster-wide axis was used for every slab. The resulting $r_{xy}$ values were pooled by Voronoi $[V,E,F]$ topology over clusters and independent simulations and divided into 20 uniform radial bins from zero to the largest pooled radius. For radial bin $[r_i,r_{i+1})$, the cylindrical-shell volume is $\Delta V_i=\pi d(r_{i+1}^{2}-r_i^{2})$. For topology $\nu=[V,E,F]$, the plotted value is $p_{\nu}(r_i)=n_{\nu i}/(N_{\nu}\Delta V_i)$, where $n_{\nu i}$ is the number of retained particles of topology $\nu$ in shell $i$ and $N_{\nu}$ is their total number over the pooled data. Thus $\sum_i p_{\nu}(r_i)\Delta V_i=1$, and $p_{\nu}(r_i)\Delta V_i$ is the probability that a randomly selected particle of topology $\nu$ lies in shell $i$.

The functions show different features depending on the group. In order of decreasing face number: the two core-particle functions decay monotonically with distance; the intermediate-particle function is constant and then decays monotonically; the two shell-particle functions show a maximum in the region $r_{xy} \simeq d$, hence their designation as `shell'; and the surface-particle function shows a local maximum in the region of $r_{xy} = 1.5d$. Polyhedra with $14$ and $13$ faces (core) tend to be localized in a thin cylinder centred around the cluster centre-of-mass, hence their characterization as belonging to core particles. Polyhedra with $11$ and $10$ faces (shell) are localized just outside of the core. Polyhedra with $12$ faces are distributed throughout the core and shell regions. The characteristic polyhedron in the hexagonal-close-packed lattice is the 12-faced trapezo-rhombic dodecahedron \cite{steinhaus1999mathematical}. 12-faced polyhedra may therefore act as candidate local seeds for more extended hexagonal ordering at stronger fields, consistent with the local ordering with hexagonal symmetry reported at strong fields for related magnetic-polymer clusters \cite{zverev2021}. Finally, the surface-layer particles possess no specific local coordination environment, and are found primarily at the largest radial distance from the cluster centre-of-mass. Importantly, the same layering structure can be found and the same conclusions can be drawn from the data corresponding to the other combinations of $\varepsilon^{*}$ and $H^{*}$ for which a layering structure was indicated by $S(q)$ in Figs.~\ref{fig:Sq_FINITE_xy_eps1} and \ref{fig:Sq_FINITE_xy_eps2}, with only minor quantitative differences. The corresponding plots are provided in the Supplementary Figs.~6 and 7.

Finally, we come back to the magnetic response. Magnetization profiles have been studied and are covered in the literature, so we do not present them again here, but provide the corresponding magnetization data in Supplementary Table~2. Having said that, it is peculiar that, while clusters formed by MCPs pay a substantial penalty in terms of initial susceptibility, they can nevertheless exhibit magnetizations comparable to or even higher than those of a good-solvent MCP suspension at moderate and strong applied fields. To the best of our knowledge, there is no compelling mechanistic explanation for how this is achieved. We think that the mechanisms enabling it are indicated by the swelling and layered structure formation observed here. Specifically, we suggest that the dipole--dipole frustration arising from competition with the Zeeman coupling is alleviated initially through swelling and, as the applied field increases, through the formation of layered internal structures. In light of the local ordering with hexagonal symmetry reported at strong fields for related magnetic-polymer clusters~\cite{zverev2021}, this structural evolution may eventually lead towards more prevalent hexagonal ordering as magnetic saturation is approached.

\subsection{The role of magnetic anisotropy} \label{sec:res_anisotropy}

An important question in magnetic soft matter research is where and how the magnetic anisotropy affects the properties of the system. Most large-scale simulations use the fixed-point-dipole representation, which neglects internal magnetic relaxation and is strictly valid only for $\sigma = \infty$ \cite{coffey2012thermal}. Although this approximation describes many equilibrium observables well, there is no general criterion for identifying whether an observable should depend on the anisotropy. Resolving that dependence is conceptually complex and computationally demanding, as illustrated by the sophistication of the methods deployed in this work. MCPs provide a good test bed for finite-anisotropy dependence across different length scales, meaning that we can observe how the inclusion or omission of the N{\'e}el relaxation mechanism affects the properties of individual MNPs, MCPs, and self-assembled clusters. From the available theoretical mean-field descriptions of semi-dilute ferrofluids with chain-formation corrections \cite{ivanov2025chain}, it is known that such mechanisms do not affect the equilibrium properties on the level of individual MNPs. But in MCPs, the translational and rotational degrees of freedom of MNPs are coupled by crosslinking between neighbours in the chain, and hence there is a tension between the orientation of the dipole on an MNP and the local orientation of the MCP chain. In other words, each MNP's anisotropy axis has a constrained orientation relative to the MCP backbone. The magnetic anisotropy can therefore affect equilibrium chain conformations.

In order to probe this question, we compared the $\sigma=5$ and $\sigma=\infty$ systems across all of the parameter combinations presented up to this point. For all of the structural and magnetic observables presented above, no statistically significant differences were found. The cluster morphologies and local structures are governed predominantly by $\lambda$, $\varepsilon^{*}$, and $H^{*}$. Nonetheless, there were some pronounced differences at the level of single MCPs within clusters.

\begin{figure}[!t]
    \centering
\subcaptionbox{\label{fig:lp_projection_eps1_0}}{\includegraphics[height=0.39\linewidth]{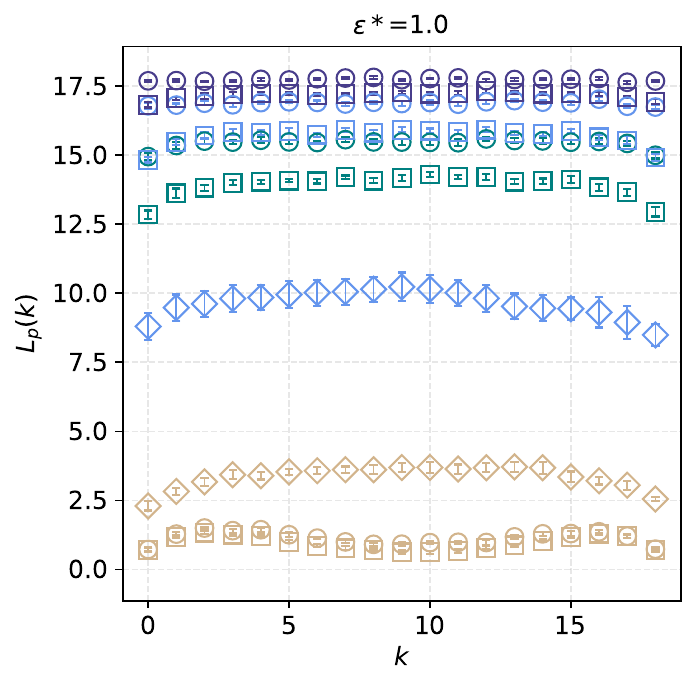}}
\subcaptionbox{\label{fig:lp_projection_eps2_0}}{\includegraphics[height=0.39\linewidth]{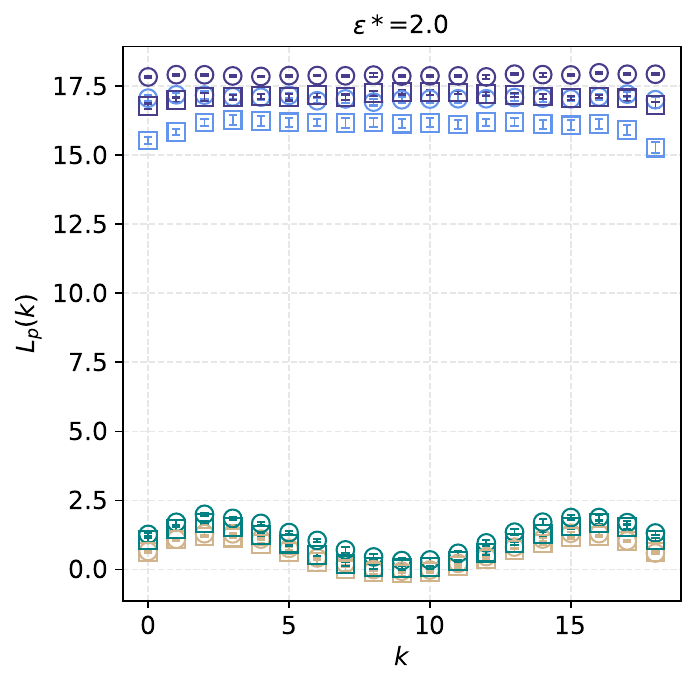}}
\subcaptionbox{}{\raisebox{0.1\linewidth}{\includegraphics[height=0.19\linewidth]{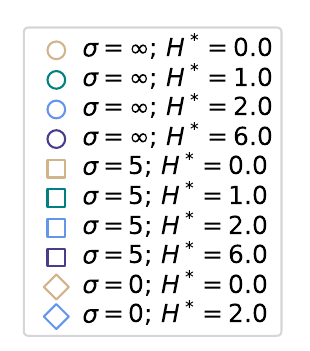}}}
    \caption{Local persistence length $L_p$ of MCPs under action of an applied magnetic field, in units of average bond length $L_b$. Panels (a) and (b) show results for systems with $\varepsilon^{*} = 1$ and $2$, respectively. The colour coding relates to the strength of the applied magnetic field, while symbol shape relates to the values of $\sigma$, all of which are given in panel (c). Error bars indicate the standard error of the mean. Note that panel (b) does not show any results for systems with $\sigma = 0$. With the definition in Eq.~(\ref{eq::lp_real}), $L_p/L_b=1$ for uncorrelated bonds and $L_p/L_b=M-1=19$ for a fully stretched MCP.}
    \label{fig:lp_master}
\end{figure}

Figure \ref{fig:lp_master} shows the local persistence length of an MCP. Persistence length is a measure of polymer stiffness, and since it can vary substantially along the chain backbone, it is a local property~\cite{schafer2004calculation} given by
\begin{equation}\label{eq::lp_real}
    \frac{L_{p}(k)}{L_b} = \left\langle \frac{\bm{a}_{k} \cdot \bm{R}_{e}}{|\bm{a}_{k}|^{2}} \right\rangle ,
\end{equation}
where $\bm{R}_{e}$ is the end-to-end separation vector, $\bm{a}_{k}$ is the separation vector between the $k^\mathrm{th}$ pair of neighbouring monomers in the chain and $L_{b}$ is the average bond-vector length~\cite{2003-rubinstein, schafer2012excluded}. The angular brackets denote a conformational ensemble average.

Looking at Fig.~\ref{fig:lp_master}, it is clear that MCPs with $\sigma = \infty$ have a rather uniform stiffness profile, which is due to the enforced alignment of the dipoles with the polymer backbone. The MCP stiffness increases with the strength of the applied magnetic field due to the aligning effect of the Zeeman coupling, regardless of the central attraction strength.

With $\sigma = 5$, $L_{p}$ shows a strong dependence on whether clusters are globular or rope-like; globular states have low persistence lengths, while MCPs aligned in rope-like clusters have high persistence lengths. The groupings of the $L_{p}$ profiles between $\varepsilon^{*}$ and $H^{*}$ are in direct correspondence with the static structure factor results shown in  Fig.~\ref{fig:Sq_FINITE_xy_eps1} and \ref{fig:Sq_FINITE_xy_eps2}. For systems with rope-like clusters, MCPs with $\sigma = 5$ are less stiff than those with $\sigma = \infty$, but the profiles are qualitatively very similar. The results for systems with globular clusters are all very similar.

Figure \ref{fig:lp_projection_eps1_0} also shows some results for systems with $\sigma=0$, $\varepsilon^{*} = 1$, and $H^{*} = 0$ and $2$. In effect, we are covering the entire $\sigma$ range, which should capture any major deviations based on anisotropy. For the $\sigma=0$ results, the nominal $H^{*}=0$ condition was implemented using a negligible residual field $H^{*}=10^{-6}$. The direction $\bm{H}_{\mathrm{tot},i}/H_{\mathrm{tot},i}$ in Eq.~(\ref{eq:spm_moment}) is undefined when $H_{\mathrm{tot},i}=0$. At $H^{*}=2$, the profile-averaged persistence length for $\sigma=0$ is approximately $36\%$ lower than for $\sigma=5$ and $39\%$ lower than for $\sigma=\infty$. Thus, the different magnetic models produce substantial differences in single-MCP stiffness even though no corresponding differences are detected in the particle-level structural observables.

As established above, the phase space is governed by the competition between the central attraction, dipole--dipole interactions, and Zeeman coupling. This in turn leads to the same cluster morphologies and internal structure/arrangement of MNPs. However, in order for this to be possible, the difference in the persistence length of MCPs based on anisotropy must somehow be compensated.

\begin{figure}[!ht]
    \centering
{\includegraphics[width=0.5\linewidth]{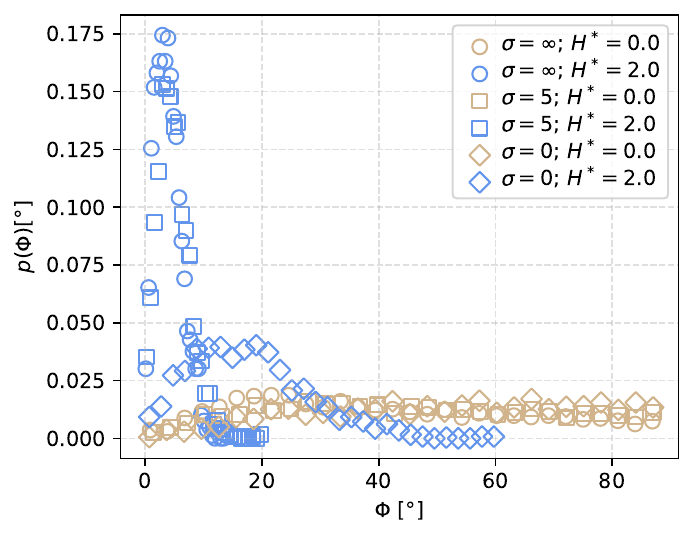}}
    \caption{Probability density for the angle $\Phi$ between the magnetization vector of an MCP and its principal axis (oriented along the positive $z$-axis direction). Comparison is made based on the anisotropy parameter $\sigma$, with and without an applied magnetic field present. The colour coding relates to the strength of the applied magnetic field, while symbol shape relates to $\sigma$, both of which are given in the legend. Results are for $\varepsilon^{*} = 1$. Here, $0^\circ \leq \Phi \leq 90^\circ$.}
    \label{fig:magn_angle_distribution}
\end{figure}

Figure \ref{fig:magn_angle_distribution} shows the probability density $p(\Phi)$, where $\Phi$ is the angle between the MCP magnetization vector $\bm{m}_{\mathrm{MCP}}=M^{-1}\sum_{i=1}^{M}\bm{\mu}_{i}$ and its principal axis. The principal axis is the eigenvector corresponding to the largest eigenvalue of the gyration tensor
\begin{equation}
    \bm{G} = \frac{1}{M}\sum^{M}_{i=1}\left( \bm{r}_{i} - \bm{r}_\mathrm{com} \right) \otimes \left( \bm{r}_{i} - \bm{r}_\mathrm{com} \right),
\label{eq::gyr_tens}
\end{equation}
where $\bm{r}_\mathrm{com}$ is the position vector of the centre of mass of the MCP, and $M$ is the number of MNPs in an MCP. The same definition is used for an assembled cluster by taking $\bm{r}_\mathrm{com}$ to be the cluster centre of mass and letting the sums run over the $|C|$ MNPs of that cluster. Figure \ref{fig:magn_angle_distribution} shows that, without an applied magnetic field, $p(\Phi)$ approximately follows the $\sin\Phi$ dependence expected for isotropically oriented vectors, regardless of $\sigma$. With an external magnetic field applied, however, there are pronounced differences depending on the value of $\sigma$. At $H^{*}=2$, the distributions show a systematic progression with decreasing $\sigma$: relative to $\sigma=\infty$, the $\sigma=5$ distribution has a slightly lower peak shifted to larger $\Phi$ and is modestly broader, while $\sigma=0$ extends the same trend with a much lower and broader peak at still larger $\Phi$. The differences in MCP stiffness are reflected in how the MCPs are arranged inside a cluster. The backbone of the MCPs studied here is accommodating enough that individual MNPs can still rearrange in order to minimize the magnetostatic energy while retaining anisotropy-independent arrangements. This systematic broadening reflects the different coupling between the equilibrium magnetization and the MCP backbone as anisotropy decreases, rather than a reduced magnetic response. Previous simulations at comparable dipolar coupling showed essentially the same per-particle magnetization for superparamagnetic and fixed-moment MCPs in sufficiently strong fields, despite different filament conformations~\cite{mostarac2020characterisation}.

Taking all of this together, magnetic-anisotropy effects do in fact lead to different internal cluster structures at the level of the MCPs in systems with coupled intraparticle and interparticle rotations, such as in suspensions of MCPs. The conformations and alignment of MCPs within clusters are quite different in the strong-anisotropy ($\sigma = \infty$ and $5$) and zero-anisotropy ($\sigma = 0$) cases. One has to look at the relevant scale, where, crucially, both translational and rotational degrees of freedom between the MNPs are coupled. The phase space is mainly limited by the competition between dipole-dipole, Zeeman and central attraction forces. In the $\sigma=0$ limit, qualitative differences are to be expected, which might be relevant for paramagnetic materials, very small superparamagnetic particles, or multicore particles.

\section{Conclusions} \label{sec:conclusions}

Suspensions of magnetic colloidal (homo)polymers (MCPs) form a field-tunable class of magnetic fluids in which self-assembled morphologies are governed by the competition between central attraction forces, dipole--dipole interactions, and Zeeman coupling under constraints arising from the polymer architecture. Central attractions favour compact, approximately isotropic aggregates. Applying a magnetic field drives a transition to cylindrically symmetric clusters. Self-assembly proceeds through irreversible merging and restructuring events, with an approximately exponential cluster number decay and a corresponding cluster size growth. Clusters with similar topologies undergo similar kinetics. Scattering analysis reveals field-induced clusters with radially layered structures. Voronoi tessellation was used to quantify a systematic increase in local free volume with increasing applied field, as well as to identify sets of dominant local particle environments corresponding to core, shell, intermediate, and surface regions. Together, these results demonstrate that strong fields do not simply elongate clusters but also reorganize their internal structures, producing amorphous aggregates with local environments compatible with local hexagonal packing. Because this organization varies systematically with the applied field, these aggregates may represent precursors of more extended hexagonal order at stronger fields, compatible with the local ordering with hexagonal symmetry reported for related magnetic-polymer clusters \cite{zverev2021}. Finally, the comparison between finite-anisotropy ($\sigma=5$), fixed-point-dipole ($\sigma=\infty$), and zero-anisotropy ($\sigma=0$) cases indicates that, for the cluster morphology and the particle-level structural observables considered here, \textit{i.e.}, the radial layering and the local packing, anisotropy has no statistically significant effect across the studied conditions. This supports the use of the fixed-dipole approximation for predicting the cluster morphology and the particle-level internal structure in MCP suspensions. Nonetheless, anisotropy strongly affects the structure at the level of the polymers: there are measurable differences in MCP local persistence length, shape, and magnetic alignment within the self-assembled morphologies, so that the same particle-level structure is realized by different chain arrangements. Whether anisotropy affects the structure therefore depends on the scale at which the structure is resolved. Overall, low-concentration suspensions of MCPs combine enhanced magneto-responsiveness with field-controllable self-assembly, offering a route to designing magnetic fluids in which structure and anisotropy can be tuned independently.

Beyond the homopolymer systems studied here, an additional opportunity arises by combining magnetic interactions with tunable solvophilic/solvophobic interactions to form magnetic copolymers, which is a line of research that is currently being pursued. This exploits an analogy between MCPs and macromolecular copolymers: MCPs could be formed from colloidal particles with different kinds of MNPs. In solutions of macromolecular copolymers, the effective interactions between solvophilic monomers are repulsive, while those between solvophobic monomers are attractive. The self-assembly of macromolecular copolymers in solution can be tailored using the chemical composition (the ratio of solvophilic to solvophobic monomers), the molecular structure (\textit{e.g.}, statistical, block, and gradient distributions of monomers), and the molecular architecture (\textit{e.g.}, linear, star, dendritic, comb, and brush polymers) \cite{zhulina1985conformations, birshtein1989scaling, halperin1987polymeric, won2003molecular, lodge2005strategies, shen1999morphological, jain2003origins, bang2006sphere, zhulina2005diblock, matsen1995phase, matsen1997block, drolet1999combinatorial, fredrickson2002field, kosovan2009amphiphilic, kuldova2010self, apostolo2018effect}. Future work should also address a possible percolation transition and connect the field-dependent internal organization quantified here with macroscopic response functions (\textit{e.g.}, susceptibility and rheology) to establish direct structure--property relationships in the broader context of MCP-based magnetic fluids.

\section*{Data availability}
Simulation data and processed analysis outputs underlying the analyses and figures are publicly available through Zenodo at DOI: 10.5281/zenodo.21936343. The simulation protocol, model parameters, computational environment, and external software dependencies are described in the manuscript and the repository documentation.

\section*{Code availability}
The simulation script, analysis notebook, and versioning information are available in the accompanying GitHub repository at \url{https://github.com/stekajack/mcp_homopolymer.git}. The open-source software used for simulation and analysis is identified in Section~\ref{sec:methods}.


\section*{Acknowledgements}
This research was funded in whole or in part by the Austrian Science Fund (FWF) 10.55776/J4915. For open access purposes, the authors have applied a CC BY public copyright license to any author accepted manuscript version arising from this submission. Computer simulations were performed at the Vienna Scientific Cluster (VSC-5). SSK was partially supported by the European Union's Horizon Europe research and innovation programme under Marie Sk\l{}odowska-Curie Actions Doctoral Network MAESTRI (grant agreement no. 101119614) and the Austrian Science Fund (FWF) [10.55776/PAT4120124, available via \url{https://www.fwf.ac.at/en/discover/research-radar}].

\section*{Author contributions}
D.M. conceived the study, developed the methodology and software, performed the simulations and analysis, curated the data, prepared the visualizations, and wrote the original manuscript. P.J.C. contributed to the conceptual development and interpretation of the work, provided supervision, and reviewed and edited the manuscript. S.S.K. provided scientific advice and supervision and reviewed and edited the manuscript. All authors discussed the results and approved the final manuscript.

\section*{Competing interests}
The authors declare no competing interests.

\end{document}